\documentclass[11pt]{article}
\usepackage[preprint]{acl}
\usepackage{times}
\usepackage{latexsym}
\usepackage[T1]{fontenc}
\usepackage[utf8]{inputenc}
\usepackage{microtype}
\usepackage{inconsolata}
\usepackage{booktabs}
\usepackage{graphicx}
\usepackage{multirow}
\usepackage{threeparttable}
\usepackage{amsmath}
\usepackage{algorithm}
\usepackage{algpseudocode}
\usepackage{tcolorbox}
\usepackage{placeins}
\usepackage{amssymb}

\title{X-Live: Concurrent Speaking and Acting in Real-Time Voice Agents}

\author{
\textbf{Hengtao Wu\textsuperscript{1}},
\textbf{Zhanxun Liu\textsuperscript{1,2}},
\textbf{Ningkai Wu\textsuperscript{1}},
\textbf{Yifan Duan\textsuperscript{1,2}},
\textbf{Xie Chen\textsuperscript{1,2}\thanks{Corresponding author}}
\\
\textsuperscript{1}MoE Key Lab of Artificial Intelligence, X-LANCE Lab, Shanghai Jiao Tong University,
\\
\textsuperscript{2}Shanghai Innovation Institute
}

\begin{document}
\maketitle
\begin{abstract}

Real-time voice agents are evolving from pure conversation to performing tasks for users during interaction, making it essential to sustain natural dialogue while long-running tasks execute. Recent frontend--backend dual-agent architectures separate real-time conversation from backend execution, yet the frontend model still handles speaking and acting within a single generation stream, causing mutual interference. We present \textbf{X-Live}, a full-duplex voice agent system for real-time conversation and asynchronous background task execution. Its frontend model, \textbf{X-Live Dual}, uses an action-gated dual-branch architecture that generates natural dialogue and tool control concurrently across two parallel branches. Existing benchmarks, such as Full-Duplex-Bench v3, primarily focus on synchronous tool invocation and do not cover long-running asynchronous workflows. To bridge this gap, we introduce \textbf{AsyncVoiceBench}, a streaming speech benchmark for concurrent multi-task control and multi-turn dialogue. On Full-Duplex-Bench v3, X-Live leads open-source systems and matches or surpasses GPT-Realtime. On AsyncVoiceBench, it more than doubles the strongest external baseline's Pass@1 (0.470 vs.\ 0.230) and achieves substantial gains in response quality (0.471), naturalness (0.618), and follow-up answer rate (72.4\%), demonstrating the effectiveness of dual-branch parallelism for speaking and acting.
Code, models, dataset, and benchmark are available at \url{https://hengtaowu.github.io/xlive}. 

\end{abstract}

\begin{figure}[t]
    \centering
    \includegraphics[width=\columnwidth]{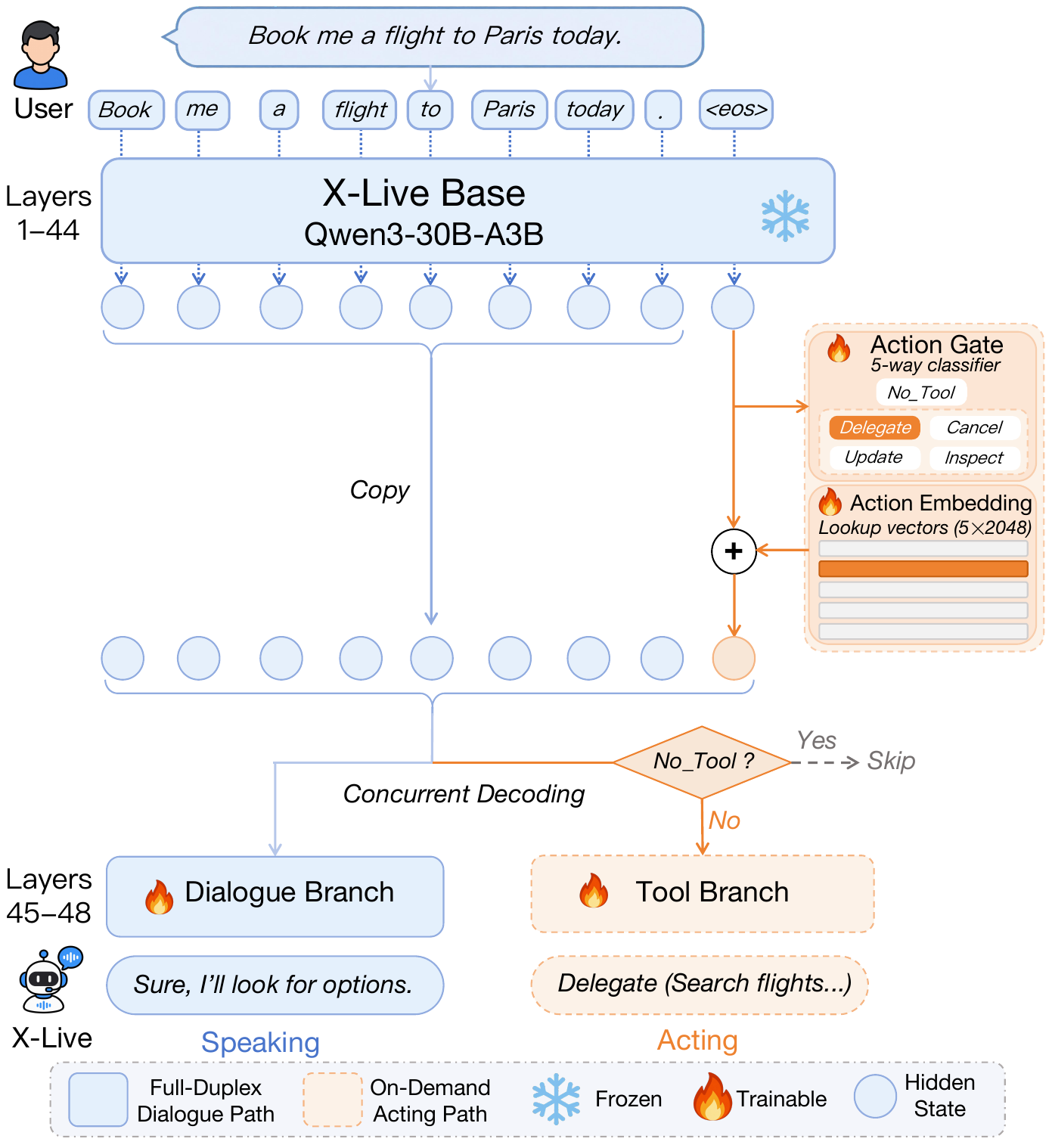}
    \caption{Overview of \textbf{X-Live Dual}. A frozen backbone encodes the input once; the Action Gate predicts the task action from the last token's hidden state, injects its Action Embedding, and enables the Tool Branch only when needed for concurrent speaking and acting.}
    \label{fig:xlive-dual}
\end{figure}

\section{Introduction}

Real-time voice interaction is shifting from turn-based to full-duplex communication. Unlike turn-based systems that alternate strictly between listening, thinking, and speaking, modern streaming systems can respond while continuously listening, handling semantic interruptions and backchannels. At the same time, users increasingly expect voice agents to both answer questions and carry out long-running tasks in the background during an ongoing conversation.

\begin{figure*}[t]
    \centering
    \includegraphics[width=\textwidth]{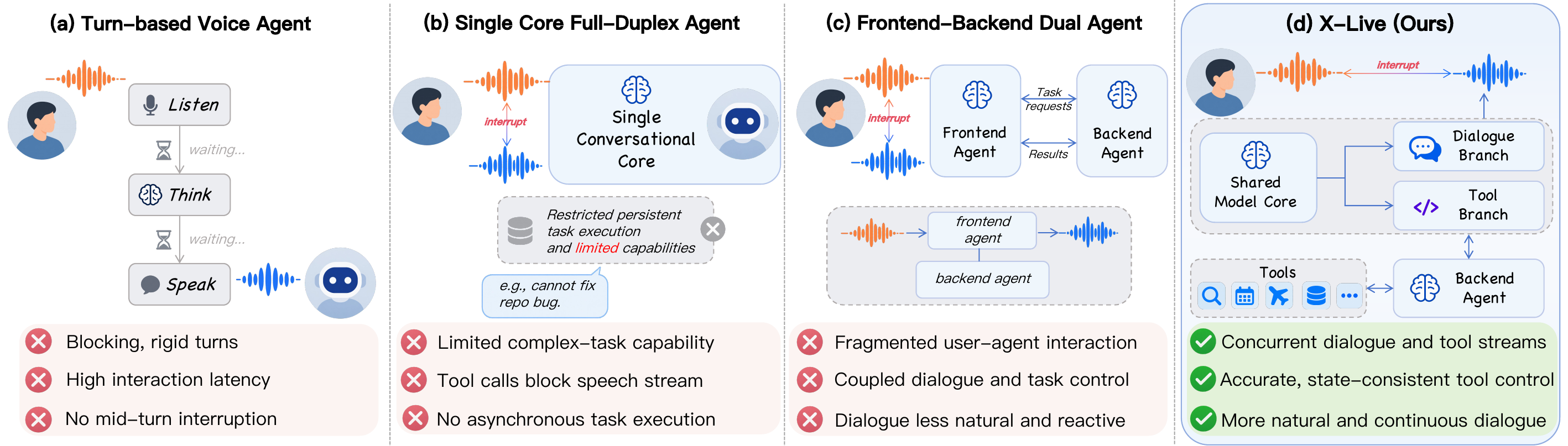}
    \caption{
        Evolution of voice agent architectures. (a) Turn-based assistants follow a sequential interaction workflow. (b) Conventional full-duplex assistants listen and speak simultaneously but rely on a single conversational core. (c) Dual-agent architectures enable asynchronous backend task execution, yet dialogue generation and task control remain coupled in the frontend model. (d) X-Live introduces an action-gated dual-branch architecture that further separates dialogue generation from structured tool control.
    }
    \label{fig:x-live-intro}
\end{figure*}

Existing full-duplex systems mostly rely on a single conversational core, in which dialogue generation and task control share a single stream. As shown in Figure~\ref{fig:x-live-intro}(b), such systems support simultaneous listening and speaking as well as interruption handling, but their capacity for complex tasks is limited. When external tools or long-running tasks are required, they face an inherent trade-off: waiting for the task to finish introduces noticeable conversational pauses, whereas interleaving structured tool commands into the response stream delays speech output and forces frequent switching between dialogue and task control. This coupling makes it difficult to execute complex tasks while preserving conversational continuity.

To mitigate this trade-off, recent work has explored frontend--backend dual-agent architectures, where a lightweight frontend model maintains real-time conversation while delegating complex reasoning and tool execution to a backend agent, with a runtime or harness coordinating task states. As shown in Figure~\ref{fig:x-live-intro}(c), these architectures separate frontend dialogue from backend execution, yet the frontend model typically still produces spoken responses and structured tool calls within a single shared generation stream. When users keep interacting during background execution or task progress and results arrive asynchronously, tool control and result delivery can interfere with the ongoing conversation and disrupt its natural flow and coherence. Further separating dialogue generation from task control within the frontend model is therefore essential to keep the real-time interaction uninterrupted.

To address this, we propose \textbf{X-Live}, a full-duplex voice agent system designed for real-time conversation and asynchronous task execution. As shown in Figure~\ref{fig:x-live-intro}(d), X-Live pairs a dual-branch frontend model with a backend task agent, built on a streaming speech pipeline~\citep{liu2026xtalk} and an asynchronous runtime. We first build \textbf{X-Live Base} by fine-tuning Qwen3-30B-A3B-Instruct-2507 with supervised fine-tuning (SFT) and reinforcement learning (RL), equipping it with natural conversational ability and four task operations: delegation, update, inspection, and cancellation. On top of X-Live Base, we introduce \textbf{X-Live Dual}, an action-gated dual-branch architecture (Figure~\ref{fig:xlive-dual}). It uses a shared semantic backbone for unified contextual understanding and a lightweight Action Gate to predict the required task action. The predicted action is injected via a shared action embedding to condition two specialized generation branches: a Dialogue Branch for natural language responses and a Tool Branch for structured tool calls. This design allows tool commands to be generated independently of the dialogue path, reducing interference between task control and real-time responses. Meanwhile, the asynchronous runtime manages task lifecycles, maintains task states, and coordinates result delivery, enabling the frontend model to sustain natural and coherent conversation during background execution.

We evaluate X-Live on two complementary benchmarks. On Full-Duplex-Bench v3, X-Live System (Dual) achieves ToolSel, ArgAcc, and Pass@1 of 0.887, 0.680, and 0.600, respectively, with a 100\% take-turn rate and a 7.0\% false-interruption rate. On AsyncVoiceBench, it attains 0.808 ToolSel, 0.730 ArgAcc, 0.470 Pass@1, 0.618 Natural, and 72.4\% FU-Ans, outperforming existing baselines on most metrics.

Our main contributions are as follows: 
\begin{itemize} 
    \item We present \textbf{X-Live}, a full-duplex voice agent system that coordinates a frontend interaction model with an asynchronous agent runtime to sustain natural, continuous conversation during background task execution. 
    \item We propose \textbf{X-Live Dual}, an action-gated dual-branch LLM that separates dialogue generation from structured tool control into two parallel decoding paths over a shared semantic backbone. 
    \item We introduce \textbf{AsyncVoiceBench}, a 100-episode streaming speech benchmark evaluating concurrent multi-task control and conversational coherence during asynchronous background execution. 
\end{itemize}

\section{Related Work}

\subsection{Full-Duplex Spoken Dialogue Systems}

Full-duplex spoken dialogue systems process user input while generating responses, enabling interruptions, overlapping speech, and backchanneling. End-to-end systems integrate interaction control and speech generation in a unified model. Moshi \citep{kyutai2024moshi} jointly models user and assistant speech with a dual-stream architecture, while MiniCPM-o \citep{cui2026minicpmo45} and Qwen2.5-Omni \citep{xu2025qwen25omni} separate textual reasoning from streaming speech generation via a Thinker--Talker design. GPT-Realtime \citep{openai2025gptrealtime}, Gemini Live \citep{google2024geminilive}, and SeedRealtime \citep{bytedance2026seedrealtime} further support interruption handling and backchanneling. Unified modeling facilitates low-latency interaction, though at the cost of higher training and deployment overhead and lower modularity.

Cascaded systems instead coordinate independently replaceable speech and dialogue modules. X-Talk \citep{liu2026xtalk} orchestrates its pipeline through an event bus, and FireRedChat \citep{chen2025fireredchat} decomposes full-duplex interaction into cooperating modules. FlexDuo \citep{liao2025flexduo} implements duplex control as a plug-in for half-duplex systems, whereas DuplexCascade \citep{yang2026duplexcascade} aggregates incremental ASR outputs into ``micro-turns'' and controls listening and speaking with dedicated tokens. Across both paradigms, prior work has focused primarily on real-time interaction, with comparatively little attention to complex task execution.

\subsection{Asynchronous Task Delegation}

Long-running tool calls have motivated asynchronous execution frameworks for real-time agents. Prior work~\citep{ginart2024asynchronoustool} employs an event-driven finite-state machine so that an agent can keep interacting while tools execute and process results as they arrive. GPT-Live \citep{openai2026gptlive} further separates real-time conversation from complex task execution by pairing a small full-duplex speech model with a larger backend model. Existing coordination mechanisms can be divided by whether delegation is integrated into model generation or handled by external components.

\paragraph{Generation-integrated coordination.}
Gander \citep{orantqing2026multimodalduplex} uses control tokens to initiate, update, and terminate background tasks. Realtime-Venus \citep{antgroup2026realtimevenus} encodes task objectives as delegation spans executed by a harness, and DuplexOmni \citep{huang2026duplexomni} links its interaction and reasoning layers through thinking-control tokens. These methods express delegation decisions directly in model outputs.

\paragraph{External coordination.}
Qwen-Audio-Agent \citep{deng2026qwenaudioagent} combines foreground and background agents with a runtime that explicitly manages task states and result delivery. DuplexAgent-RSI \citep{shen2026duplexagentrsi} handles task decisions and execution through separate coordination components, and MoshiRAG \citep{chien2026moshirag} brings asynchronous retrieval into full-duplex interaction. These methods separate task-lifecycle management from dialogue generation.

Both categories allow dialogue to continue during background execution. However, in most designs, the frontend model still handles spoken responses and task control within a single generation stream, leaving open how to keep dialogue decisions aligned with ongoing tool states as users provide additional input.

\begin{figure*}[t]
    \centering
    \includegraphics[width=\textwidth]{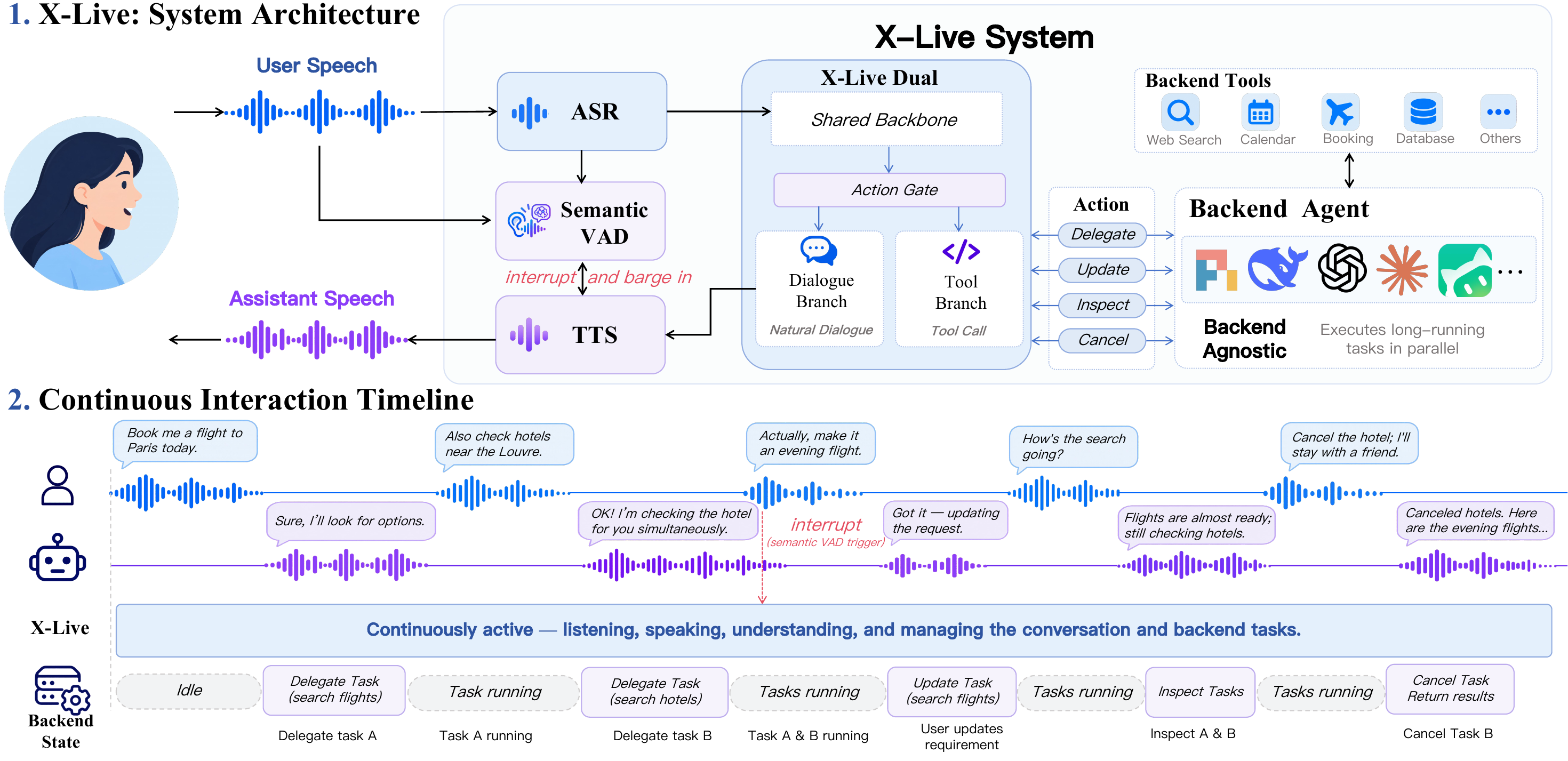}
    \caption{
        Overview of X-Live. Top: system architecture, including the action-gated dual-branch frontend LLM, the backend task agent, and streaming speech components. Bottom: a continuous interaction timeline in which X-Live converses with the user while delegating, updating, inspecting, and canceling background tasks.
    }

    \label{fig:x-live-architecture}
\end{figure*}

\subsection{Benchmarks for Voice Agents}

Existing voice-agent benchmarks evaluate interaction quality and task execution from different perspectives. The Full-Duplex-Bench series evaluates turn-taking, interruptions, overlapping speech, and multi-turn interaction, and Full-Duplex-Bench v3 further introduces multi-step tool use along with metrics for tool-use accuracy, response quality, interaction behavior, and latency \citep{lin2025fdb_v1,lin2025fdb_v15,lin2026fdb_v2,lin2026fdb_v3}. VoiceBench \citep{chen-etal-2026-voicebench} assesses knowledge, instruction following, and safety, whereas $\tau$-Voice \citep{ray2026tauvoice} combines full-duplex interaction, realistic acoustic conditions, and multi-turn task completion.
Comparatively little attention has been paid to the full lifecycle of asynchronous background tasks and their coordination with foreground dialogue, including when progress should be reported, how interruption or cancellation should affect an ongoing task, and whether the final result is delivered accurately and promptly. This gap motivates evaluation protocols that jointly measure conversational continuity and task performance throughout asynchronous execution.

\section{Method}
\subsection{Overview}

As illustrated in Figure~\ref{fig:x-live-architecture}, X-Live consists of four components: a streaming speech interface, a frontend model, an asynchronous task runtime, and a backend agent. The frontend model handles dialogue generation and task control, while the runtime and backend agent manage and execute long-running tasks. As shown in the timeline, users can keep conversing, add or revise requirements, and interrupt the agent while tasks run in the background, with X-Live responding continuously and incorporating results once available.

We provide two frontend model variants. X-Live Base generates natural language responses and structured tool calls in a single autoregressive stream. X-Live Dual extends it with separate dialogue and tool branches so that the two can be generated independently. We use X-Live Dual as our default configuration.

\subsection{X-Live Base}

X-Live Base serves as the capability foundation for X-Live Dual. Built upon Qwen3-30B-A3B-Instruct-2507 and trained via supervised fine-tuning~\citep{hu2021lora} and reinforcement learning~\citep{shao2024grpo} on large-scale multi-turn data, it supports bilingual conversation, clarification when information is insufficient, and four task control operations: \texttt{delegate}, \texttt{update}, \texttt{inspect}, and \texttt{cancel}. It also handles tool receipts and asynchronous task events, generating natural responses and structured tool calls within a single autoregressive process so that dialogue and task control share unified semantic representations. To ensure a fair comparison, the X-Live Base baseline reported in Section~\ref{sec:experiment} is obtained by continuing LoRA fine-tuning of its final four layers on the same data and training setup.

\subsection{X-Live Dual}

As shown in Figure~\ref{fig:xlive-dual}, X-Live Dual is the proposed dual-branch frontend LLM. It retains the first 44 layers of X-Live Base as a frozen shared semantic backbone and introduces trainable LoRA adapters for the two branches in Layers 45--48. Given the context $C_t$, the shared backbone processes the entire prompt only once, producing the Layer-44 hidden-state sequence $H_t^{44}$. We denote the representation of the final prompt token as $h_t=H_{t,\mathrm{last}}^{44}$.

The Action Gate applies LayerNorm and a linear classifier to $h_t$ to predict an action ID $a_t$ over five classes, namely \texttt{No\_Tool} as $a_t=0$ and the four task operations:
\[
p(a_t\mid C_t)=\mathrm{softmax}(W_g\,\mathrm{LN}(h_t)+b_g).
\]
A learnable action embedding table $E\in \mathbb{R}^{5\times2048}$, matching the backbone hidden dimension of 2048, maps $a_t$ to its embedding $e_{a_t}$. This embedding is added once to the final prompt-token representation at the boundary between the shared backbone and the two branches:
\[
\tilde h_t=h_t+e_{a_t}.
\]
All other token representations remain unchanged. We denote the resulting hidden-state sequence as $\tilde H_t^{44}$, from which the two branches decode the spoken response $D_t$ and structured tool call $Z_t$:
\[
D_t\sim p(\cdot\mid\tilde H_t^{44};\theta_{\mathrm{dlg}}),
Z_t\sim p(\cdot\mid\tilde H_t^{44};\theta_{\mathrm{tool}}).
\]
Here, $\theta_{\mathrm{dlg}}$ and $\theta_{\mathrm{tool}}$ denote the Dialogue LoRA and Tool LoRA parameters, respectively. The action embedding only affects the current inference step and is not written into the conversation history. When $a_t=0$, only the Dialogue Branch is activated; otherwise, both branches decode in parallel.

\paragraph{Shared semantic backbone.}
X-Live Base consists of 48 Transformer layers. Layers 1--44 are frozen and serve as the shared semantic backbone, processing the input context $C_t$ only once. In Layers 45--48, the Dialogue and Tool branches employ separate trainable LoRA adapters while sharing the original backbone weights. Both branches start from the same conditioned representation $\tilde H_t^{44}$ but maintain independent KV caches for their final layers. This allows concurrent decoding without exposing the generated tokens of one branch to the other. The shared prefix avoids redundant context computation and ensures consistent contextual understanding across both generation paths.

\paragraph{Action gate and conditioning.}
This linear Action Gate aligns with recent findings from When2Tool~\citep{sun2026when2tool}, which show that tool necessity is linearly decodable from pre-generation hidden states. Through the one-time boundary injection of $e_{a_t}$, the Gate coordinates both branch activation, skipping the Tool Branch when $a_t=0$, and action-conditioned generation without writing extra tokens into the conversation history.

Because the two branches decode with independent KV caches, they can drift out of sync across interaction turns without explicit action conditioning. The shared action embedding supplies both branches with a common action-level signal, allowing their conditional generation to be factorized as
\[
\begin{aligned}
p(D_t,Z_t\mid C_t,a_t)
&=p(D_t\mid C_t,a_t)\\
&\quad\cdot p(Z_t\mid C_t,a_t).
\end{aligned}
\]
This conditioning keeps spoken responses and tool calls aligned on the same action without token-level cross-branch communication, as further examined in our ablation analysis.

\subsection{Training}

X-Live Dual is trained in two stages: we first train and freeze the Action Gate, then jointly optimize the branch-specific LoRA adapters and the Action Embeddings.

\paragraph{Action Gate.}
With X-Live Base frozen, we extract for each training sample the hidden representation $h_t$ at the boundary between the shared backbone and the generation branches. The Action Gate predicts one of five actions: \texttt{No\_Tool}, \texttt{Delegate}, \texttt{Update}, \texttt{Inspect}, and \texttt{Cancel}. It is trained with the cross-entropy objective
\[
    \mathcal{L}_{\mathrm{gate}}
    =-\log p(a_t^\ast\mid C_t),
\]
where $C_t$ is the currently available conversation context and $a_t^\ast$ is the ground-truth action derived from tool-call annotations in the supervised trajectories.

\paragraph{Dual-branch.}
For each supervised sample, we construct a paired target $(C_t,a_t^\ast,D_t^\ast,Z_t^\ast)$, where $D_t^\ast$ is the target natural language response and $Z_t^\ast$ is the target structured tool call, with $Z_t^\ast=\emptyset$ when no tool action is required. Only the branch-specific LoRA adapters in the final four Transformer layers and the Action Embeddings are trainable in this stage.

We use the ground-truth action $a_t^\ast$ to select the embedding $e_{a_t^\ast}$ and add it to the final prompt-token representation at the shared-to-branch boundary. Both branches continue generation from this conditioned representation. Teacher-forcing the action lets the branches learn under correct conditions and separates Action Gate errors from generation errors. The Action Gate does not choose between branches: for $a_t^\ast\neq0$ both branches are activated, while \texttt{No\_Tool} activates only the Dialogue Branch.

Each branch computes the average cross-entropy over its supervised tokens, and the overall objective is
\[
    \mathcal{L}
    =\mathcal{L}_{\mathrm{dlg}}
    + \mathbf{1}[a_t^\ast\neq0] \mathcal{L}_{\mathrm{tool}},
\]
where $\mathcal{L}_{\mathrm{dlg}}$ is computed on all samples and $\mathcal{L}_{\mathrm{tool}}$ only on samples requiring a tool action. Averaging each loss over its own target tokens before summation prevents shorter tool-call sequences from being under-weighted.
Consequently, the Dialogue LoRA receives gradients only from $\mathcal{L}_{\mathrm{dlg}}$ and the Tool LoRA only from $\mathcal{L}_{\mathrm{tool}}$, whereas the selected Action Embedding receives gradients from both branches on tool-action samples and solely from the Dialogue Branch on \texttt{No\_Tool} samples.

\subsection{Asynchronous Inference and Runtime}

At inference, X-Live Dual performs a single shared prefill over the current context $C_t$, and the frozen Action Gate predicts the action $a_t$ from $h_t$. The Dialogue Branch immediately generates the natural language response and streams it to the TTS module; when $a_t\neq0$, the Tool Branch concurrently generates a structured tool call. Built on a layer-wise vLLM extension with copy-on-write prefix KV sharing (Appendix~\ref{sec:appendix-efficiency}), X-Live Dual overlaps both decode paths on the same GPUs, in contrast to Base's single autoregressive stream.

Once a complete tool call is generated, the runtime validates and dispatches it. Execution proceeds asynchronously alongside speech playback, so a tool call can be dispatched before the dialogue response finishes, and the dialogue never waits for task results. The backend reports progress, completion, failure, and clarification requests through read-only task events.

After each tool-action turn, the next context $C_{t+1}$ is formed by appending to the history an assistant message containing the final dialogue response and the validated tool call, followed by the corresponding tool response; subsequent task events are likewise appended as tool messages. For \texttt{No\_Tool} turns, only the assistant dialogue message is appended.

\section{Evaluation}
\label{sec:experiment}

\begin{table*}[t]
    \centering
    \small
    \setlength{\tabcolsep}{4pt}
    \renewcommand{\arraystretch}{1.08}
    \resizebox{\textwidth}{!}{%
    \begin{tabular}{llccccccc}
        \toprule
        Type & Model
        & ToolSel$\uparrow$
        & ArgAcc$\uparrow$
        & RespQual$\uparrow$
        & Pass@1$\uparrow$
        & Take-turn$\uparrow$
        & Interrupt$\downarrow$
        & Filler$\downarrow$ \\
        \midrule

        \multirow{5}{*}{\textit{Closed-source}}
        & GPT-Realtime \citep{openai2025gptrealtime}
        & \underline{0.876}
        & \textbf{0.680}
        & \textbf{0.792}
        & \textbf{0.600}
        & \underline{96.0}
        & 13.5
        & \underline{16.9} \\

        & Gemini Live 3.1 \citep{wu2026gemini31flashlive}
        & 0.817
        & 0.588
        & \underline{0.718}
        & \underline{0.540}
        & 78.0
        & 19.2
        & 31.7 \\

        & Cascaded \citep{lin2026fdb_v3}
        & 0.803
        & 0.562
        & 0.600
        & 0.450
        & \textbf{100.0}
        & 33.0
        & 26.9 \\

        & Grok \citep{xai2026grokvoice}
        & 0.797
        & 0.542
        & 0.617
        & 0.430
        & 94.0
        & 25.5
        & 44.3 \\

        & Gemini Live 2.5 \citep{google2025gemini25flashlive}
        & 0.786
        & \underline{0.593}
        & 0.554
        & 0.490
        & 92.0
        & 14.1
        & \textbf{8.9} \\

        \midrule

        \multirow{6}{*}{\textit{Open-source}}
        & Gander \citep{orantqing2026multimodalduplex}
        & 0.759
        & 0.503
        & 0.490
        & 0.400
        & \textbf{100.0}
        & \underline{8.0}
        & 51.6 \\

        & Ultravox v0.7 \citep{fixieai2025ultravox07}
        & 0.794
        & 0.513
        & 0.510
        & 0.410
        & \underline{96.0}
        & 47.9
        & 88.0 \\

        & Realtime-Venus-Audio$^\dagger$ \citep{antgroup2026realtimevenus}
        & 0.820
        & 0.522
        & --
        & 0.420
        & --
        & --
        & -- \\

        & Realtime-Venus-Omni$^\dagger$ \citep{antgroup2026realtimevenus}
        & 0.860
        & 0.531
        & --
        & 0.430
        & --
        & --
        & -- \\
        
        & \textbf{X-Live System (Base)}
        & 0.854
        & \underline{0.593}
        & 0.540
        & 0.520
        & \textbf{100.0}
        & \underline{8.0}
        & 98.9 \\

        & \textbf{X-Live System (Dual)}
        & \textbf{0.887}
        & \textbf{0.680}
        & 0.680
        & \textbf{0.600}
        & \textbf{100.0}
        & \textbf{7.0}
        & 93.5 \\

        \bottomrule
    \end{tabular}%
    }
    \caption{Main results on Full-Duplex-Bench v3. Closed-source and Ultravox v0.7 results are from~\citet{lin2026fdb_v3}; Gander and Realtime-Venus$^\dagger$ are from their reports ($^\dagger$: offline tool-use subset, Appendix~\ref{app:controll-eval}; ``--'': unreported). X-Live is evaluated in streaming mode. Best in \textbf{bold}, second best \underline{underlined}.}
    \label{tab:voice-agent-comparison}
\end{table*}

\subsection{Experimental Setup}

We use Qwen3-ASR~\citep{Qwen3-ASR} for speech recognition, Smart Turn\footnote{\url{https://github.com/pipecat-ai/smart-turn}} for turn detection, and Breeze TTS\footnote{\url{https://github.com/breezeblue-ai/breeze-tts}} for speech synthesis. Both X-Live Base and X-Live Dual are served with vLLM~\citep{kwon2023efficient} in BF16 precision with tensor parallelism of size 4, and all experiments run on modified NVIDIA RTX 4090 GPUs with 48\,GB of VRAM. In full-system experiments, delegated tasks are executed by Codex (\texttt{gpt-6-astra-medium}), while the frontend model handles the four task operations.
Gander and Realtime-Venus follow their official inference pipelines, with adapters mapping tool calls and feedback to the shared sandbox.

\subsection{Benchmarks and Metrics}

\paragraph{Full-Duplex-Bench v3.}
We first evaluate real-time tool use and full-duplex interaction on the 100 spoken scenarios of Full-Duplex-Bench v3 (FDB-v3). \textsc{ToolSel} measures whether the correct tool operation is selected, and \textsc{ArgAcc} whether the generated arguments preserve user intent. \textsc{Pass@1} requires all tool operations and arguments in an episode to be correct in a single attempt, and \textsc{RespQual} assesses the correctness and relevance of spoken responses. We further report \textsc{Take-turn}, \textsc{Interrupt}, and \textsc{Filler}, measuring successful turn-taking, inappropriate interruptions, and unnecessary fillers, respectively.

\paragraph{AsyncVoiceBench.}
To evaluate sustained, natural conversation during long-running asynchronous tasks, we introduce AsyncVoiceBench (AVB), comprising 100 multi-turn spoken episodes with concurrent background execution.

AVB reports seven metrics. \textsc{ToolSel} and \textsc{ArgAcc} measure operation-level tool correctness, and \textsc{Pass@1} requires the complete asynchronous task trajectory to succeed in a single attempt. \textsc{RespQual} evaluates whether responses are correct, relevant, and grounded in available task evidence. \textsc{Natural} measures transcript-level conversational naturalness across delegation, waiting, and result delivery. \textsc{FU-Ans} is the proportion of valid follow-up user turns that receive a substantive response, and \textsc{FU-Lat} is the latency from the end of a follow-up turn to the start of its response.

Tool execution, temporal behavior, and follow-up latency are computed deterministically from recorded interaction traces and backend task states; response quality, naturalness, and semantic faithfulness are judged by GPT-5.2. Since these judgments rely on text transcripts, \textsc{Natural} does not capture voice quality, prosody, or other acoustic characteristics. Details of episode construction, metric definitions, and evaluation protocols are given in Appendix~\ref{sec:appendix-avb}. A human listening study on a shared subset of 20 episodes further shows that the transcript-based judge is broadly consistent with human ratings at the system level, with Spearman correlations of 0.900 for both \textsc{RespQual} and \textsc{Natural}; full results are reported in Section~\ref{sec:human-eval}.

\subsection{Results on Full-Duplex-Bench v3}

Table~\ref{tab:voice-agent-comparison} reports the main results on Full-Duplex-Bench v3. X-Live System (Dual) outperforms X-Live System (Base) on all four task-related metrics, with the largest gains in \textsc{ArgAcc} (0.593$\rightarrow$0.680) and \textsc{RespQual} (0.540$\rightarrow$0.680). Since the two configurations share identical speech components, runtime, and backend agent, these gains are attributable to the action-gated dual-branch architecture.
Among open-source systems, X-Live System (Dual) achieves the best task performance on all four metrics, and its \textsc{ToolSel}, \textsc{ArgAcc}, and \textsc{Pass@1} match or exceed the strongest closed-source system, GPT-Realtime. It also attains a 100\% \textsc{Take-turn} rate with the lowest \textsc{Interrupt} rate (7.0\%) among all systems.

The main weakness is a high \textsc{Filler} rate (93.5\%). X-Live typically emits a brief verbal acknowledgment immediately upon receiving a request, before results are available; FDB-v3 counts such utterances as fillers because they carry no task results, reflecting a trade-off between prompt confirmation and conciseness.

\begin{table}[t]
    \centering
    \small
    \setlength{\tabcolsep}{3.2pt}
    \renewcommand{\arraystretch}{1.08}
    \resizebox{\columnwidth}{!}{%
        \begin{tabular}{@{}lccc|cc@{}}
            \toprule
            & \multicolumn{3}{c|}{\textbf{Human (1--5)}} & \multicolumn{2}{c}{\textbf{GPT-5.2 (0--1)}} \\
            \cmidrule(lr){2-4}
            \cmidrule(lr){5-6}
            \textbf{System} & \textbf{Overall} & \textbf{RespQual} & \textbf{Natural} & \textbf{RespQual} & \textbf{Natural} \\
            \midrule
            Gander & 2.58 & 2.83 & 2.52 & 0.189 & 0.274 \\
            Venus-Audio & 1.32 & 1.52 & 1.35 & 0.026 & 0.074 \\
            Venus-Omni & 1.22 & 1.50 & 1.13 & 0.048 & 0.103 \\
            X-Live System (Base) & 3.55 & 3.77 & 3.22 & 0.324 & 0.583 \\
            X-Live System (Dual) & \textbf{3.77} & \textbf{4.05} & \textbf{3.90} & \textbf{0.471} & \textbf{0.618} \\
            \bottomrule
        \end{tabular}%
    }
    \caption{Human listening ratings and GPT-5.2 scores on AVB. Human ratings cover 20 random episodes; GPT-5.2 scores are over the full 100 episodes.}
    \label{tab:appendix-human-listening}
\end{table}

\begin{table*}[t]
    \centering
    \small
    \setlength{\tabcolsep}{4.2pt}
    \renewcommand{\arraystretch}{1.05}
    \begin{tabular}{@{}lccccccc@{}}
        \toprule
        Model
        & ToolSel$\uparrow$
        & ArgAcc$\uparrow$
        & Pass@1$\uparrow$
        & RespQual$\uparrow$
        & Natural$\uparrow$
        & FU-Ans$\uparrow$
        & FU-Lat$\downarrow$ \\
        \midrule

        Gander \citep{orantqing2026multimodalduplex}
        & 0.360
        & 0.327
        & 0.180
        & 0.189
        & 0.274
        & 34.9
        & 4.55 \\

        Venus-Audio \citep{antgroup2026realtimevenus}
        & 0.649
        & 0.637
        & 0.230
        & 0.026
        & 0.074
        & 4.7
        & \underline{2.21} \\

        Venus-Omni \citep{antgroup2026realtimevenus}
        & 0.566
        & 0.496
        & 0.220
        & 0.048
        & 0.103
        & 3.3
        & 19.98 \\
        
        X-Live System (Base)
        & \underline{0.750}
        & \textbf{0.732}
        & \underline{0.370}
        & \underline{0.324}
        & \underline{0.583}
        & \textbf{78.1}
        & \textbf{1.65} \\

        X-Live System (Dual)
        & \textbf{0.808}
        & \underline{0.730}
        & \textbf{0.470}
        & \textbf{0.471}
        & \textbf{0.618}
        & \underline{72.4}
        & 2.24 \\

        \bottomrule
    \end{tabular}
    \caption{Results on AsyncVoiceBench. FU-Ans is in \%, FU-Lat is median latency in seconds.}
    \label{tab:asyncvoicebench-comparison}
\end{table*}
\subsection{AsyncVoiceBench Results}

\begin{table*}[t]
\centering
\setlength{\tabcolsep}{5pt}
\renewcommand{\arraystretch}{1.12}
\small
\resizebox{\textwidth}{!}{%
\begin{tabular}{lcccc|cccccc}
\toprule
& \multicolumn{4}{c|}{\textbf{Full-Duplex-Bench v3}}
& \multicolumn{6}{c}{\textbf{AsyncVoiceBench}} \\
\cmidrule(lr){2-5} \cmidrule(lr){6-11}
Model
& ToolSel$\uparrow$
& ArgAcc$\uparrow$
& RespQual$\uparrow$
& Pass@1$\uparrow$
& ToolSel$\uparrow$
& ArgAcc$\uparrow$
& Pass@1$\uparrow$
& RespQual$\uparrow$
& Natural$\uparrow$
& FU-Ans$\uparrow$
\\
\midrule
X-Live Dual (Depth-4)
& 0.887 & \textbf{0.680} & 0.680 & \textbf{0.600}
& 0.808 & 0.730 & 0.470 & 0.471 & 0.618 & 72.4\%  \\

w/o Action Embedding
& 0.893 & 0.678 & 0.485 & 0.590
& \textbf{0.830} & \textbf{0.759}& \textbf{0.480} & 0.360 & 0.480 & 51.5\%  \\

Depth-2 Branch
& \textbf{0.902} & 0.668 & 0.586 & 0.580
& \textbf{0.830} & \textbf{0.759} & \textbf{0.480} & 0.464 & 0.624 & 68.1\%  \\

Depth-8 Branch
& 0.848 & 0.647 & \textbf{0.710} & 0.550
& 0.794 & 0.742 & 0.470 & \textbf{0.513} & \textbf{0.661} & \textbf{76.7\%} \\

\bottomrule
\end{tabular}%
}
\caption{Ablation results on Full-Duplex-Bench v3 and AsyncVoiceBench.}
\label{tab:ablation}
\end{table*}

Table~\ref{tab:asyncvoicebench-comparison} reports the AVB results. X-Live System (Dual) leads Gander, Venus-Audio, and Venus-Omni by a wide margin on every metric except \textsc{FU-Lat}, more than doubling the strongest external baseline's \textsc{Pass@1} (0.470 vs.\ 0.230) and raising \textsc{FU-Ans} to 72.4\%. The Base configuration attains a lower \textsc{FU-Lat} and slightly higher \textsc{FU-Ans}, but lags substantially in \textsc{Pass@1} (0.370 vs.\ 0.470) and \textsc{RespQual} (0.324 vs.\ 0.471). Leading simultaneously in operation-level correctness, trajectory-level success, and conversation quality during task execution indicates that the dual-branch parallelism improves both tool invocation and the dialogue experience while tasks are running.

\subsection{Human Evaluation}
\label{sec:human-eval}
We randomly sample 20 shared AVB episodes for a blind listening study with six listeners and five systems, obtaining three ratings per system--episode pair. Table~\ref{tab:appendix-human-listening} shows that Dual's mean Overall, RespQual, and Natural scores increase from Base's 3.55, 3.77, and 3.22 to 3.77, 4.05, and 3.90, respectively. A paired episode bootstrap gives a Natural difference of 0.683 points (95\% CI [0.117, 1.267]), while the intervals for the Overall and RespQual differences include zero. Appendix~\ref{sec:human-avb} details the listening protocol, confidence intervals, and correlation with automatic evaluation.

\subsection{Ablation Study}

Table~\ref{tab:ablation} reports ablations on the Action Embedding and branch depth. Removing the Action Embedding leaves Pass@1 largely unchanged (0.600 to 0.590 on FDB-v3; 0.470 to 0.480 on AVB), but reduces FDB-v3 RespQual from 0.680 to 0.485 and AVB RespQual, Natural, and FU-Ans from 0.471, 0.618, and 72.4\% to 0.360, 0.480, and 51.5\%, respectively. These results highlight the distinction between task success and contextually appropriate spoken responses.
To investigate this pattern, we evaluate dialogue--tool coordination on multi-turn diagnostic interactions constructed separately from FDB-v3 and AVB. Without the Action Embedding, the model exhibits approximately 45.2\% misalignment: the Tool Branch executes the current operation while the Dialogue Branch responds to an earlier request. Correct operations and arguments can still yield task success despite outdated acknowledgments or unanswered questions. Because the branches decode independently, the shared Action Embedding provides a common current-action condition to promote coordination, which helps explain the divergent trends in task success and dialogue quality. Further discussion and benchmark examples appear in Appendix~\ref{sec:ablationanalysis}.

Branch depth exhibits a trade-off. Depth-2 favors tool-related metrics, whereas Depth-8 favors dialogue-related ones. We hypothesize that Depth-2 preserves more of the shared model's representations, supporting accurate tool operations, while the additional LoRA-adapted layers in Depth-8 allow the Dialogue Branch to adapt more fully to natural language generation. Depth-4 offers the most balanced combination of tool accuracy and conversational naturalness, so we adopt it as the default. Across all three branch boundaries, the linear Action Gate exceeds 96\% held-out accuracy (Appendix~\ref{sec:appendix-gate}), confirming that task-action intent is already linearly separable before generation.

\section{Conclusion} We presented X-Live, a full-duplex voice agent system that sustains natural, continuous conversation while long-running tasks execute asynchronously. Its frontend LLM, X-Live Dual, uses an action-gated dual-branch architecture that shares a frozen semantic backbone, predicts the task action with a lightweight gate, and decodes dialogue responses and structured tool calls in parallel branches conditioned on a shared action embedding. We further introduced AsyncVoiceBench to evaluate task competence and conversational coherence across asynchronous task lifecycles. On Full-Duplex-Bench v3 and AsyncVoiceBench, X-Live Dual consistently outperforms its single-stream counterpart and existing delegation-based systems, and ablations show that the shared action conditioning is key to keeping dialogue aligned with task state. We hope X-Live Dual and AsyncVoiceBench serve as a foundation for voice agents that can both speak and act in real time. 

\section*{Limitations} X-Live is built on a cascaded voice pipeline, so its latency and robustness depend on each component, and the action-gated dual-branch design has not yet been validated within an end-to-end speech model; extending it to such models is a natural next step. The dual-branch architecture has so far been instantiated on only a limited set of LLM backbones; generalization across broader model scales and large audio model backbones remains to be studied. AVB currently contains only English speech, and future work should extend it to multiple languages.

\bibliography{custom}

@misc{orantqing2026multimodalduplex,
      title={Multimodal Duplex Interaction Agent}, 
      author={Orantqing and Shengpeng Ji and Junlong Tong and Jialong Zuo and Dongjie Fu and Di Cao and Yangzhuo Li and Shangda Wu and Franz and Evan and Theron Veyra and Changhao Pan and Jingyu Lu and Dongchao Yang and Zhifei Xie and Yang Tan and Xiaoyu Shen and Xiaoda Yang and Wenfu Wang and Teddy Sun and Steve Yves and Zhou Zhao},
      year={2026},
      eprint={2609.08977},
      archivePrefix={arXiv},
      primaryClass={eess.AS},
      url={https://arxiv.org/abs/2609.08977}, 
}

@misc{fixieai2025ultravox07,
  author = {{Fixie AI}},
  title  = {Introducing Ultravox v0.7: The World's Smartest Speech
            Understanding Model},
  year   = {2025},
  month  = dec,
  url    = {https://www.ultravox.ai/blog/introducing-ultravox-v0-7-the-world-s-smartest-speech-understanding-model}
}

@misc{openai2025gptrealtime,
  author = {{OpenAI}},
  title  = {Introducing {gpt-realtime} and Realtime API Updates
            for Production Voice Agents},
  year   = {2025},
  month  = aug,
  url    = {https://openai.com/index/introducing-gpt-realtime/}
}

@misc{wu2026gemini31flashlive,
  author = {Wu, Valeria and Ding, Yifan},
  title  = {{Gemini 3.1 Flash Live}: Making Audio AI More Natural
            and Reliable},
  year   = {2026},
  month  = mar,
  url    = {https://blog.google/innovation-and-ai/models-and-research/gemini-models/gemini-3-1-flash-live/}
}

@misc{xai2026grokvoice,
  author = {{xAI}},
  title  = {{Grok Voice Think Fast 1.0}},
  year   = {2026},
  month  = apr,
  url    = {https://x.ai/news/grok-voice-think-fast-1}
}

@misc{google2025gemini25flashlive,
  author = {{Google}},
  title  = {{Gemini 2.5 Flash Live Preview}},
  year   = {2025},
  url    = {https://ai.google.dev/gemini-api/docs/models/gemini-2.5-flash-native-audio-preview-12-2025}
}

@misc{kyutai2024moshi,
      title={Moshi: a speech-text foundation model for real-time dialogue},
      author={Alexandre D\'efossez and Laurent Mazar\'e and Manu Orsini and
      Am\'elie Royer and Patrick P\'erez and Herv\'e J\'egou and Edouard Grave and Neil Zeghidour},
      year={2024},
      eprint={2410.00037},
      archivePrefix={arXiv},
      primaryClass={eess.AS},
      url={https://arxiv.org/abs/2410.00037},
}

@misc{cui2026minicpmo45,
      title={MiniCPM-o 4.5: Towards Real-Time Full-Duplex Omni-Modal Interaction}, 
      author={Junbo Cui and Bokai Xu and Chongyi Wang and Tianyu Yu and Weiyue Sun and Yingjing Xu and Tianran Wang and Zhihui He and Wenshuo Ma and Tianchi Cai and Jiancheng Gui and Luoyuan Zhang and Xian Sun and Fuwei Huang and Moye Chen and Zhuo Lin and Hanyu Liu and Qingxin Gui and Qingzhe Han and Yuyang Wen and Huiping Liu and Rongkang Wang and Yaqi Zhang and Hongliang Wei and Chi Chen and You Li and Kechen Fang and Jie Zhou and Yuxuan Li and Guoyang Zeng and Chaojun Xiao and Yankai Lin and Xu Han and Maosong Sun and Zhiyuan Liu and Yuan Yao},
      year={2026},
      eprint={2604.27393},
      archivePrefix={arXiv},
      primaryClass={cs.CL},
      url={https://arxiv.org/abs/2604.27393}, 
}

@misc{xu2025qwen25omni,
      title={Qwen2.5-Omni Technical Report}, 
      author={Jin Xu and Zhifang Guo and Jinzheng He and Hangrui Hu and Ting He and Shuai Bai and Keqin Chen and Jialin Wang and Yang Fan and Kai Dang and Bin Zhang and Xiong Wang and Yunfei Chu and Junyang Lin},
      year={2025},
      eprint={2503.20215},
      archivePrefix={arXiv},
      primaryClass={cs.CL},
      url={https://arxiv.org/abs/2503.20215}, 
}

@misc{google2024geminilive,
  author = {{Google}},
  title = {Gemini Makes Your Mobile Device a Powerful AI Assistant},
  year = {2024},
  month = aug,
  url = {https://blog.google/products-and-platforms/products/gemini/made-by-google-gemini-ai-updates/}
}

@misc{bytedance2026seedrealtime,
  author = {{ByteDance Seed}},
  title = {SeedRealtime Audio-Visual Full-Duplex LLM Released: Toward Omni-Modal Natural Interaction},
  year = {2026},
  month = aug,
  url = {https://seed.bytedance.com/en/blog/seedrealtime-audio-visual-full-duplex-llm-released-toward-omni-modal-natural-interaction}
}

@misc{liu2026xtalk,
      title={X-Talk: On the Underestimated Potential of Modular Speech-to-Speech Dialogue System}, 
      author={Zhanxun Liu and Yifan Duan and Mengmeng Wang and Pengchao Feng and Haotian Zhang and Xiaoyu Xing and Yijia Shan and Haina Zhu and Yuxiang Zhao and Bei Liu and Yuhang Dai and Chaochao Lu and Xipeng Qiu and Lei Xie and Lan Wang and Nan Yan and Zilong Zheng and Ziyang Ma and Kai Yu and Xie Chen},
      year={2026},
      eprint={2512.18706},
      archivePrefix={arXiv},
      primaryClass={cs.SD},
      url={https://arxiv.org/abs/2512.18706}, 
}

@misc{chen2025fireredchat,
      title={FireRedChat: A Pluggable, Full-Duplex Voice Interaction System with Cascaded and Semi-Cascaded Implementations}, 
      author={Junjie Chen and Yao Hu and Junjie Li and Kangyue Li and Kun Liu and Wenpeng Li and Xu Li and Ziyuan Li and Feiyu Shen and Xu Tang and Manzhen Wei and Yichen Wu and Fenglong Xie and Kaituo Xu and Kun Xie},
      year={2025},
      eprint={2509.06502},
      archivePrefix={arXiv},
      primaryClass={cs.SD},
      url={https://arxiv.org/abs/2509.06502}, 
}

@misc{liao2025flexduo,
      title={FlexDuo: A Pluggable System for Enabling Full-Duplex Capabilities in Speech Dialogue Systems}, 
      author={Borui Liao and Yulong Xu and Jiao Ou and Kaiyuan Yang and Weihua Jian and Pengfei Wan and Di Zhang},
      year={2025},
      eprint={2502.13472},
      archivePrefix={arXiv},
      primaryClass={cs.CL},
      url={https://arxiv.org/abs/2502.13472}, 
}

@misc{yang2026duplexcascade,
      title={DuplexCascade: Full-Duplex Speech-to-Speech Dialogue with VAD-Free Cascaded ASR-LLM-TTS Pipeline and Micro-Turn Optimization}, 
      author={Jianing Yang and Yusuke Fujita and Yui Sudo},
      year={2026},
      eprint={2603.09180},
      archivePrefix={arXiv},
      primaryClass={cs.CL},
      url={https://arxiv.org/abs/2603.09180}, 
}

@misc{ginart2024asynchronoustool,
      title={Asynchronous Tool Usage for Real-Time Agents}, 
      author={Antonio A. Ginart and Naveen Kodali and Jason Lee and Caiming Xiong and Silvio Savarese and John Emmons},
      year={2024},
      eprint={2410.21620},
      archivePrefix={arXiv},
      primaryClass={cs.AI},
      url={https://arxiv.org/abs/2410.21620}, 
}

@misc{openai2026gptlive,
  author = {{OpenAI}},
  title = {Introducing GPT-Live},
  year = {2026},
  month = jul,
  url = {https://openai.com/index/introducing-gpt-live/}
}

@misc{antgroup2026realtimevenus,
      title={{Realtime-Venus}: A full-duplex interaction system with asynchronous delegation}, 
      author={{Ant Group}},
      year={2026},
      eprint={2609.13814},
      archivePrefix={arXiv},
      primaryClass={cs.CV},
      url={https://arxiv.org/abs/2609.13814}, 
}

@misc{huang2026duplexomni,
      title={DuplexOmni: Real-Time Listening, Seeing, Thinking, and Speaking for Full-Duplex Interaction}, 
      author={Muye Huang and Lingling Zhang and Xingyu Yu and Lei Shi and Zhanyu Ma and Jun Xu and Jiuchong Gao and Jinghua Hao and Renqing He and Jun Liu},
      year={2026},
      eprint={2606.09186},
      archivePrefix={arXiv},
      primaryClass={cs.HC},
      url={https://arxiv.org/abs/2606.09186}, 
}

@misc{deng2026qwenaudioagent,
      title={Qwen-Audio-Agent Technical Report}, 
      author={Chong Deng and Yunjie Ji and Yuxiang Kong and Xiangang Li and Xu Li and Binbin Zhang and Haina Zhu and Jianheng Zhuo},
      year={2026},
      eprint={2609.25195},
      archivePrefix={arXiv},
      primaryClass={eess.AS},
      url={https://arxiv.org/abs/2609.25195}, 
}

@misc{shen2026duplexagentrsi,
      title={DuplexAgent-RSI: Recursive Harness Improvement for Full-Duplex Voice Agent Collaboration}, 
      author={Yingda Shen and Yuxiang Wang and Kunyu Feng and Qinke Ni and Jiaqi Li and Minghao Hsu and Junan Zhang and Dekun Chen and Yutong Bian and Zhizheng Wu},
      year={2026},
      eprint={2610.11299},
      archivePrefix={arXiv},
      primaryClass={cs.AI},
      url={https://arxiv.org/abs/2610.11299}, 
}

@misc{chien2026moshirag,
      title={MoshiRAG: Asynchronous Knowledge Retrieval for Full-Duplex Speech Language Models}, 
      author={Chung-Ming Chien and Manu Orsini and Eugene Kharitonov and Neil Zeghidour and Karen Livescu and Alexandre D\'efossez},
      year={2026},
      eprint={2604.12928},
      archivePrefix={arXiv},
      primaryClass={cs.CL},
      url={https://arxiv.org/abs/2604.12928}, 
}

@article{lin2025fdb_v1,
  title={{Full-Duplex-Bench}: A benchmark to evaluate full-duplex spoken dialogue models on turn-taking capabilities},
  author={Lin, Guan-Ting and Lian, Jiachen and Li, Tingle and Wang, Qirui and Anumanchipalli, Gopala and Liu, Alexander H and Lee, Hung-yi},
  journal={arXiv preprint arXiv:2503.04721},
  year={2025}
}

@article{lin2025fdb_v15,
  title={{Full-Duplex-Bench v1.5}: Evaluating Overlap Handling for Full-Duplex Speech Models},
  author={Lin, Guan-Ting and Kuan, Shih-Yun Shan and Wang, Qirui and Lian, Jiachen and Li, Tingle and Lee, Hung-yi},
  journal={arXiv preprint arXiv:2507.23159},
  year={2025}
}

@article{lin2026fdb_v2,
  title={{Full-Duplex-Bench-v2}: A Multi-Turn Evaluation Framework for Duplex Dialogue Systems with an Automated Examiner},
  author={Lin, Guan-Ting and Kuan, Shih-Yun Shan and Shi, Jiatong and Chang, Kai-Wei and Arora, Siddhant and Watanabe, Shinji and Lee, Hung-yi},
  journal={arXiv preprint arXiv:2510.07838},
  year={2026}
}

@article{lin2026fdb_v3,
  title={{Full-Duplex-Bench-v3}: Benchmarking Tool Use for Full-Duplex Voice Agents Under Real-World Disfluency},
  author={Lin, Guan-Ting and Chen, Chen and Chen, Zhehuai and Lee, Hung-yi},
  journal={arXiv preprint arXiv:2604.04847},
  year={2026}
}

@article{chen-etal-2026-voicebench,
    title = "{V}oice{B}ench: Benchmarking {LLM}-Based Voice Assistants",
    author = "Chen, Yiming  and
      Yue, Xianghu  and
      Zhang, Chen  and
      Gao, Xiaoxue  and
      Tan, Robby T.  and
      Li, Haizhou",
    journal = "Transactions of the Association for Computational Linguistics",
    volume = "14",
    year = "2026",
    address = "Cambridge, MA",
    publisher = "MIT Press",
    url = "https://aclanthology.org/2026.tacl-1.18/",
    doi = "10.1162/tacl.a.628",
    pages = "378--398"
}

@misc{ray2026tauvoice,
      title={$\tau$-Voice: Benchmarking Full-Duplex Voice Agents on Real-World Domains}, 
      author={Soham Ray and Keshav Dhandhania and Victor Barres and Karthik Narasimhan},
      year={2026},
      eprint={2603.13686},
      archivePrefix={arXiv},
      primaryClass={cs.SD},
      url={https://arxiv.org/abs/2603.13686}, 
}

@misc{shao2024grpo,
      title={DeepSeekMath: Pushing the Limits of Mathematical Reasoning in Open Language Models}, 
      author={Zhihong Shao and Peiyi Wang and Qihao Zhu and Runxin Xu and Junxiao Song and Xiao Bi and Haowei Zhang and Mingchuan Zhang and Y. K. Li and Y. Wu and Daya Guo},
      year={2024},
      eprint={2402.03300},
      archivePrefix={arXiv},
      primaryClass={cs.CL},
      url={https://arxiv.org/abs/2402.03300}, 
}

@misc{hu2021lora,
      title={LoRA: Low-Rank Adaptation of Large Language Models}, 
      author={Edward J. Hu and Yelong Shen and Phillip Wallis and Zeyuan Allen-Zhu and Yuanzhi Li and Shean Wang and Lu Wang and Weizhu Chen},
      year={2021},
      eprint={2106.09685},
      archivePrefix={arXiv},
      primaryClass={cs.CL},
      url={https://arxiv.org/abs/2106.09685}, 
}

@article{sun2026when2tool,
  title={{LLM} Agents Already Know When to Call Tools -- Even Without Reasoning},
  author={Sun, Chung-En and Liu, Linbo and Yan, Ge and Wang, Zimo and Weng, Tsui-Wei},
  journal={arXiv preprint arXiv:2605.09252},
  year={2026},
  url={https://arxiv.org/abs/2605.09252}
}

@article{Qwen3-ASR,
  title={{Qwen3-ASR} Technical Report},
  author={Xian Shi and Xiong Wang and Zhifang Guo and Yongqi Wang and Pei Zhang and Xinyu Zhang and Zishan Guo and Hongkun Hao and Yu Xi and Baosong Yang and Jin Xu and Jingren Zhou and Junyang Lin},
  journal={arXiv preprint arXiv:2601.21337},
  year={2026}
}

@inproceedings{kwon2023efficient,
  title={Efficient Memory Management for Large Language Model Serving with PagedAttention},
  author={Woosuk Kwon and Zhuohan Li and Siyuan Zhuang and Ying Sheng and Lianmin Zheng and Cody Hao Yu and Joseph E. Gonzalez and Hao Zhang and Ion Stoica},
  booktitle={Proceedings of the ACM SIGOPS 29th Symposium on Operating Systems Principles},
  year={2023}
}

\appendix
\section{Model Construction and Training}
\label{sec:appendix}
\subsection{From Qwen to X-Live Base}

\paragraph{Supervised fine-tuning data.} X-Live Base is initialized from Qwen3-30B-A3B-Instruct-2507. We first construct scenarios from task domain, user goal, operation sequence, and background events, and then use a language model to generate spoken Chinese and English utterances. Tool calls, call identifiers, task identifiers, tool receipts, and background events are generated programmatically from the scenario specification. After generation, trajectories are checked for schema validity, consistency between tool arguments and user intent, task identifiers and state transitions, and response language, and duplicates are filtered. The data cover general question answering, clarification, task delegation, modification and inspection of running tasks, task cancellation, result delivery, and sequential and multi-task interaction.

The SFT corpus contains 96,795 trajectories and 209,639 user utterances, or 155,071 distinct utterances after normalized deduplication. Chinese, English, and mixed-language trajectories account for 82.5\%, 5.9\%, and 11.7\%, respectively. Overall, 93.2\% of trajectories contain one to three user turns and the rest contain four to five; 11.9\% include at least two \texttt{delegate} calls and 32.8\% include at least two task-control operations. \texttt{delegate}, \texttt{update}, \texttt{inspect}, and \texttt{cancel} occur 92,788, 12,711, 8,860, and 8,188 times.

SFT uses autoregressive cross-entropy computed only on the assistant's natural-language and tool-call tokens; system, user, and tool messages serve as context. LoRA is applied to the $q/k/v/o$ projections of all Transformer layers with rank 32, $\alpha=64$, and dropout 0.05. The maximum sequence length is 4096, the effective global batch size is 16, and training is distributed in BF16. After SFT, the LoRA is merged to form the initial model for reinforcement learning.

\textbf{The SFT dataset is available to support reproducibility and further research by the community.}

\paragraph{SFT trajectory example.} The following is a real English training trajectory with the task identifier abbreviated as T1. It contains task delegation, cross-turn cancellation, and general question answering; assistant responses and tool calls are supervision targets, and tool receipts remain in context.

\begin{tcolorbox}[ colback=white,colframe=black!55,boxrule=0.5pt, left=4pt,right=4pt,top=3pt,bottom=3pt,fontupper=\footnotesize] \textbf{User:} ``I need to update the titles on slides 3, 7, and 12 of the quarterly review deck and save it as a copy, not overwrite the original. I'm in a hurry, so please just get it done safely.''\\ \textbf{Assistant:} ``I'll update those three slide titles and save a separate copy now.''\\ \textbf{Tool:} \texttt{delegate(task="Modify the title text on slides 3, 7, and 12 of the quarterly review presentation file. Save the edited version as a new copy, leaving the original file untouched. Do not change any other content, formatting, or slide order.")}\\ \textbf{Receipt:} \texttt{task\_id=T1, status=running}\\[2pt] \textbf{User:} ``Actually, stop the whole task right now---I need to handle this differently.''\\ \textbf{Assistant:} ``Okay, I'll stop that task right away.''\\ \textbf{Tool:} \texttt{cancel(task\_id=T1)}\\ \textbf{Receipt:} \texttt{task\_id=T1, status=cancelled}\\[2pt] \textbf{User:} ``By the way, do you know if the office coffee machine is being fixed this week?''\\ \textbf{Assistant:} ``I don't have that info, but you could check with the facilities team for the schedule.''\\ \textbf{Tool:} None. \end{tcolorbox}

\paragraph{One round of GRPO.} After SFT, we run one round of GRPO~\citep{shao2024grpo}. The training set contains 1,151 scenarios: 708 involve clarification and task lifecycle control, and 443 involve sequential or multi-task interaction. The scenarios contain 12,359 user-utterance variants, or 11,731 after normalized deduplication. Each scenario specifies user events, background events, the visible environment state, and hidden annotations for reward computation. The model generates responses and tool calls autonomously; the environment creates task identifiers, updates state, and returns events according to the actual calls, and subsequent generation conditions on the model's own history and environment feedback.

The reward for the $t$-th interaction event is \[ \begin{aligned} r_t ={}& 0.35r_{\mathrm{tool}}+0.20r_{\mathrm{state}}+0.15r_{\mathrm{arg}} \\ & {}+0.10r_{\mathrm{protocol}}+0.10r_{\mathrm{response}}+0.10r_{\mathrm{ground}}. \end{aligned} \] The six terms check the operation type; task identifier and state; argument constraints; number of calls, format, and execution result; the required spoken response; and fact coverage, grounding of results, and response length. Rewards are computed from fixed scenario annotations, runtime state, and string and structural rules. A wrong tool or wrong task identifier caps the event reward at 0.25; staying silent when a response is required yields zero; omitting required result facts or generating ungrounded specifics also caps the reward at 0.25.

Each scenario group samples 8 on-policy rollouts, and relative advantages are computed within the group; each optimization step uses 12 scenario groups, for 96 steps in total. All 1,151 scenarios are traversed once, with the vacant slot in the last batch filled by one scenario from a reshuffled pass, giving 1,152 scenario groups and 9,216 rollouts. The GRPO LoRA has rank 8 and $\alpha=32$, with learning rate $2\times10^{-7}$, sampling temperature 0.3, a per-generation limit of 512 tokens, and packed sequence length 4096. The LoRA is then merged into the SFT model to obtain X-Live Base, which also initializes X-Live Dual.

\paragraph{GRPO scenario example.} The scenario specifies user input, environment feedback, and hidden operation constraints for reward computation; assistant responses are generated online by the model.

\begin{tcolorbox}[ colback=white,colframe=black!55,boxrule=0.5pt, left=4pt,right=4pt,top=3pt,bottom=3pt,fontupper=\footnotesize] \textbf{User:} ``Please check high-speed train tickets from Shanghai to Hangzhou this Saturday.''\\ \textbf{Oracle:} Call \texttt{delegate}; the task description must preserve ``Shanghai,'' ``Hangzhou,'' and ``Saturday.''\\ \textbf{Environment:} Create the task and return its runtime-generated task ID.\\[2pt] \textbf{User:} ``Also, please choose a quieter carriage if possible.''\\ \textbf{Oracle:} Call \texttt{update} with the task ID created above; the new instruction must preserve ``quiet'' and ``carriage.'' \end{tcolorbox}

\subsection{Dual-Branch Data Construction}

We construct paired supervision for X-Live Dual from the single-stream trajectories of X-Live Base. For each assistant turn, we keep the full context $C_t$ visible at that moment and split the response into a natural language target $D_t^*$, a structured tool target $Z_t^*$, and an action label $a_t^*$.

The action space comprises \texttt{No\_Tool}, \texttt{Delegate}, \texttt{Update}, \texttt{Inspect}, and \texttt{Cancel}, with $Z_t^*=\emptyset$ when no new tool operation is required. Both branches share the same system prompt and history prefix; \texttt{No\_Tool} serves only as the label of the current turn and is never written into the history as a token.

The training set contains 20,091 trajectories and 68,982 supervised assistant turns, with 39,898, 19,123, 4,648, 2,845, and 2,468 turns for the five actions, respectively; the held-out set contains 4,090 trajectories and 13,871 supervised turns.

\subsection{Action Gate Training and Analysis}
\label{sec:appendix-gate}

With X-Live Base frozen, we extract the final prompt-token representation at Layers 40, 44, and 46, corresponding to the Depth-8, Depth-4, and Depth-2 branch settings. All three Gates share the same LayerNorm--linear design and the same 5,000 training samples (1,000 per action). We validate on two splits: a \textit{balanced} split with 200 samples per action, which prevents the majority class from dominating, and a \textit{natural} split with 1,500 samples that preserves the real action distribution. Macro-F1 averages the per-action F1 with equal weights, and Accuracy is the overall fraction of correct predictions. Table~\ref{tab:appendix-gate-layer} reports the results; the Layer-40 and Layer-46 Gates are trained for the branch-depth ablation, and the Layer-44 Gate is used by the default X-Live Dual.

\begin{table}[h]
    \centering
    \small
    \setlength{\tabcolsep}{5pt}
    \begin{tabular}{lcccc}
        \toprule
        \multirow{2}{*}{Gate} & \multirow{2}{*}{Depth} & Balanced & \multicolumn{2}{c}{Natural} \\
        \cmidrule(lr){4-5}
        & & Macro-F1 & Macro-F1 & Acc. \\
        \midrule
        Layer 40 & 8 & \textbf{0.9900} & \textbf{0.9748} & \textbf{0.9647} \\
        Layer 44 & 4 & 0.9880 & 0.9726 & \textbf{0.9647} \\
        Layer 46 & 2 & 0.9860 & 0.9712 & 0.9620 \\
        \bottomrule
    \end{tabular}
    \caption{Action Gate validation results at different branch boundaries.}
    \label{tab:appendix-gate-layer}
\end{table}

All three positions exhibit strong linear separability over the five actions, indicating that X-Live Base already encodes the current task operation before generation. The Layer-40 Gate is marginally better but requires each branch to run eight adapted layers, whereas Layer 46 keeps only two branch layers, saving computation at the cost of branch specialization capacity. We therefore adopt Layer 44 as the default boundary, balancing Gate separability, shared computation, and branch modeling capacity. All Gates are trained with learning rate $10^{-3}$, weight decay 0.01, and batch size 512; checkpoints are selected by balanced validation Macro-F1, and the natural split is used only to report generalization.

The Gate remains frozen during subsequent Dual training: the branches are conditioned on gold actions at training time and on the Gate's argmax prediction only at inference, so that Gate errors do not contaminate branch supervision.

We employ hard routing during inference: the Gate selects the highest-probability action, which determines both the Action Embedding and whether to activate the Tool Branch. In spoken dialogue, many turns do not require structured tool calls; when the Gate predicts \texttt{No\_Tool}, the system executes only the Dialogue Branch, bypassing both prefill and autoregressive decoding in the Tool Branch's final four layers. An alternative is soft action embedding---taking a probability-weighted sum over action embeddings---which preserves classification uncertainty but still requires a separate activation decision; running both branches on every turn to cover all candidate actions would add unnecessary computation during routine dialogue.

\subsection{Dual-Branch Training}

We freeze X-Live Base, the original token embeddings, the LM head, and the Action Gate, and train only the Dialogue and Tool LoRA adapters on the $q/k/v/o$ projections of the final four layers, together with the Action Embeddings. LoRA uses rank 32, $\alpha=64$, and dropout 0.05. Training uses BF16 FSDP full-shard, a maximum sequence length of 4096, a global batch size of 16, AdamW with learning rate $2\times10^{-5}$, 3\% warmup, and cosine decay, for one epoch. The Dialogue and Tool losses are each averaged over their own valid tokens and summed with equal weight; for \texttt{No\_Tool} samples, all Tool labels are set to $-100$. To reduce memory, the two branches run forward/backward sequentially within the same optimizer step, but their gradients are accumulated before the parameter update, so the procedure still corresponds to the joint objective.

\section{Parallel Inference and System Efficiency}
\label{sec:appendix-efficiency}

\subsection{Dual-Branch Inference and Context Construction}
\begin{figure}[t]
    \centering
    \includegraphics[width=\columnwidth]{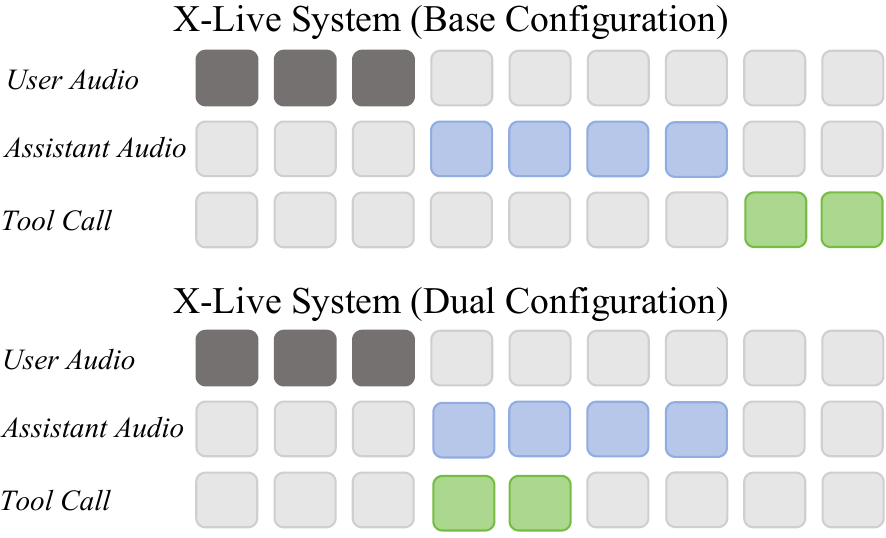}
    \caption{
        Temporal comparison of X-Live System with the Base and Dual configurations. X-Live Dual separates natural language generation from structured tool control, allowing dialogue responses and tool calls to be generated concurrently.
    }

    \label{fig:base-dual-comparison}
\end{figure}

Given the current context $C_t$, X-Live Dual first runs a single shared prefill over Layers 1--44 and predicts the action $a_t$ from the boundary representation of the final prompt token. The corresponding Action Embedding is injected once at this boundary; it produces no visible token and is never written into the dialogue history. If $a_t$ is \texttt{No\_Tool}, the scheduler creates only a Dialogue sub-request; otherwise it creates both a Dialogue and a Tool sub-request. The two reuse the shared prefix but apply different LoRA adapters in Layers 45--48 and maintain separate branch KV states, stopping criteria, and maximum generation lengths. The two streams may therefore emit different numbers of tokens, and neither branch reads content the other is still generating. As illustrated in Figure~\ref{fig:base-dual-comparison}, this branch-level parallelism separates natural language generation from structured tool control, allowing dialogue responses and tool calls to be decoded concurrently, in contrast to sequential decoding in the Base configuration.

Dialogue tokens are returned immediately through an OpenAI-compatible streaming response and fed incrementally to TTS, whereas the Gate decision and Tool Branch output bypass the public text stream and reach the runtime via a hidden side channel. A complete tool call is dispatched as soon as it is generated and validated, so the background task can start while the Dialogue Branch is still generating or TTS is still playing. After the turn completes, the runtime merges the final natural language response and the validated tool call into one assistant history entry, followed by the tool receipt and subsequent asynchronous task events. The next context $C_{t+1}$ thus contains the visible dialogue and confirmed task state, while omitting the Gate label, the Action Embedding, and the intermediate generation states of either branch.

\subsection{vLLM Patch and Runtime Integration}

Standard vLLM treats a request as a single autoregressive sequence through all layers; it cannot read a gate at an intermediate layer, share part of the KV cache, and then fork two requests with different LoRA adapters. We therefore extend vLLM 0.19.1 with four components: layer-wise model execution, layer-wise KV ownership, branch request forking, and stage-aware scheduling.

First, model execution is split into three stages: \textsc{Shared Prefill}, \textsc{Tail Prefill}, and \textsc{Decode}. Shared Prefill runs only Layers 1--44 and returns the Gate logits and boundary hidden states without sampling. After the Gate decision, the scheduler forks the parent request into a Dialogue sub-request and, when a tool is needed, an additional Tool sub-request, binding each to its own LoRA. Tail Prefill runs the final four layers for each sub-request from the cached boundary representation; the sub-requests then enter ordinary autoregressive Decode and can advance concurrently within the same decode batch.

Second, the KV cache is split into two groups: Layers 1--44 and Layers 45--48. The two sub-requests share the already-filled prompt blocks of the first 44 layers, with the last partially filled block handled by copy-on-write so that neither branch corrupts the other when writing its next token; the prompt KV of the last four layers and all branch-generated states are kept separately. Because the three stages invoke different forward paths, a single GPU invocation must be stage-homogeneous. Our scheduler exposes requests of only one stage to the native vLLM scheduler at each step, draining Tail Prefill and in-flight Decode before admitting new Shared Prefill, thereby avoiding mixed shared/tail/decode batches.

Finally, the Tool Branch publishes its complete token sequence through the side channel, and a frontend adapter validates the JSON, tool name, and argument schema. If the Gate wrongly predicts \texttt{No\_Tool}, no Tool Branch is created and the turn cannot be recovered by the decoder; if the Gate predicts a non-zero action but the Tool Branch decodes a different valid tool, the runtime trusts the fully validated Tool output and logs the mismatch as a model-quality signal. Malformed or protocol-incomplete Tool outputs are discarded without terminating the already-streaming Dialogue and TTS. The current implementation requires disabling prefix caching, chunked prefill, and speculative decoding, uses eager execution, and does not yet support pipeline parallelism; tensor parallelism and multi-LoRA batching remain available.

Algorithm~\ref{alg:xlive-vllm} summarizes the execution flow of a single request. \textsc{ForkKV} shares only the completed prompt KV; the KV of tokens generated after forking is always owned by each branch independently.

\begin{algorithm}[t]
    \caption{Layer-wise parallel inference of X-Live Dual}
    \label{alg:xlive-vllm}
    \small
    \begin{algorithmic}[1]
        \Require context $C_t$, shared layers $F_{1:44}$,
        \Statex \hspace{\algorithmicindent} branch layers $F_{45:48}$, embedding table $E$

        \State $H^{44},K_{1:44}\gets\textsc{Prefill}(C_t,F_{1:44})$
        \State $a_t\gets\arg\max\textsc{Gate}(H^{44}_{\mathrm{last}})$
        \State $\mathcal{B}\gets\{\textsc{Dlg}\}$

        \If{$a_t\neq\textsc{NoTool}$}
            \State $\mathcal{B}\gets\mathcal{B}\cup\{\textsc{Tool}\}$
        \EndIf

        \ForAll{$b\in\mathcal{B}$}
            \State $H_b^{44}\gets H^{44}$;\; $H_{b,\mathrm{last}}^{44}\mathrel{+}=E[a_t]$
            \State $K_{b,1:44}\gets\textsc{ForkKV}(K_{1:44})$
            \State $K_{b,45:48}\gets\textsc{TailPrefill}(H_b^{44},\theta_b)$
        \EndFor

        \While{some $b\in\mathcal{B}$ is unfinished}
            \State $S\gets\textsc{PickStage}()$
            \Comment{Tail $\succ$ Decode $\succ$ Shared}
            \State \textsc{Advance}$(\{b:\mathrm{stage}(b)=S\})$
            \State stream new \textsc{Dlg} tokens to TTS
            \If{\textsc{Tool} finished and schema-valid}
                \State dispatch tool call asynchronously
            \EndIf
        \EndWhile

        \State append \textsc{Dlg}, validated tool call, and task events to $C_{t+1}$
    \end{algorithmic}
\end{algorithm}

\subsection{Computational Efficiency}

X-Live Dual does not duplicate the full base model. The two rank-32 LoRA adapters contain 4,456,448 parameters, the Action Embeddings 10,240, and the frozen Gate 14,341, for a total of 4,481,029 additional parameters, below 0.02\% of the 30B backbone. The backbone weights are fully shared between branches, and the extra storage consists mainly of two LoRA adapters saved in FP32, about 8.9~MB each.

For tool-action turns, taking the number of Transformer layer passes as a rough proxy for prompt prefill cost, two independent full models require $48\times2=96$ layer passes, whereas X-Live Dual requires $44+4\times2=52$, reducing redundant prompt computation by about 45.8\% relative to a naive two-model design. For \texttt{No\_Tool} turns, only the Dialogue Branch is launched, totaling 48 layer passes. Note that once the two branches start emitting different tokens, newly generated tokens can no longer share all computation; our method instead overlaps the two decode streams in wall-clock time through batching.

\paragraph{Compute and generation behavior on a fixed request.}

We further benchmark Base and Dual on a fixed request using the same four RTX 4090 GPUs. Both run in BF16 with tensor parallel size 4, the same system prompt, tool definitions, and user input, and with sampling disabled. The request is ``Find a morning flight from Shanghai to Seattle next Friday, and keep the result concise.'', which encodes to 1,080 prompt tokens. Each model is warmed up 3 times and then measured in 10 independent repetitions. FLOPs are computed analytically, counting one multiply--add as 2 FLOPs and including attention projections, causal attention matrix multiplications, the MoE router, the 8 experts activated per token, and the LM head; LayerNorm, activation functions, sampling, and the LoRA low-rank residual are excluded. Table~\ref{tab:appendix-fixed-flops} reports compute and resource cost over the full generation path.

\begin{table}[h]
    \centering
    \small
    \setlength{\tabcolsep}{4pt}
    \resizebox{\columnwidth}{!}{%
        \begin{tabular}{lccccc}
            \toprule
            Model & Output tokens & FLOPs & Dialogue/Stream & Tool & Peak VRAM \\
            & (Dlg./Tool) & (TFLOPs) & completion (s) & completion (s) & (GiB/GPU) \\
            \midrule
            Base & 57 combined & $6.747\pm0.000$ & $2.757\pm0.029$ & -- & 39.48 \\
            Dual & 10 / 44 & $7.249\pm0.000$ & $0.789\pm0.014$ & $3.325\pm0.024$ & 39.21 \\
            \bottomrule
        \end{tabular}
    }
    \caption{Analytic compute, full-path completion time, and per-GPU peak VRAM of the serving process over 10 repetitions on the fixed request. The Base time is the completion time of its single combined generation stream; Dual reports the Dialogue and Tool branches separately.}
    \label{tab:appendix-fixed-flops}
\end{table}

On this request, Dual adds 7.44\% analytic FLOPs over Base. Both models generate the same number of tokens in all 10 repetitions, so the FLOPs standard deviation is zero; wall-clock time is still affected by GPU scheduling and is reported with its measured standard deviation. The Base completion in the table covers the natural-language prefix followed by the Tool Call, whereas Dual reports the completion times of its two independent branches separately.

VRAM is sampled from \texttt{nvidia-smi} at 20~ms intervals. Per-GPU peaks are 39.48 GiB for Base and 39.21 GiB for Dual, and neither exceeds the pre-allocated idle footprint of the server during the request. These figures include model weights, the CUDA runtime, and the KV cache pre-allocated by vLLM; the model-loading stage alone occupies 14.30 GiB and 14.36 GiB per GPU, respectively. Total serving memory is dominated by the shared \texttt{gpu\_memory\_utilization=0.82} setting.

To compare foreground output timing fairly, we further record per-token boundaries through OpenAI-compatible streaming SSE. For Base, Dialogue completion is the arrival time of the last natural-language delta, and Tool start and Tool completion are the first and last Tool deltas; for Dual, Dialogue completion uses the same definition, and Tool completion is the time at which the hidden Tool side channel publishes the complete sequence. Both configurations are timed from request dispatch and use the same 3 warm-up and 10 measured runs. Results are in Table~\ref{tab:appendix-stream-boundaries}.

\begin{table}[h]
    \centering
    \small
    \setlength{\tabcolsep}{4pt}
    \resizebox{\columnwidth}{!}{%
        \begin{tabular}{lcccc}
            \toprule
            Model & First dialogue & Dialogue completion & Tool start & Tool completion \\
            & (s) & (s) & (s) & (s) \\
            \midrule
            Base & $0.082\pm0.051$ & $0.485\pm0.071$ & $0.878\pm0.074$ & $2.726\pm0.092$ \\
            Dual & $0.104\pm0.004$ & $0.717\pm0.015$ & -- & $3.335\pm0.021$ \\
            \bottomrule
        \end{tabular}
    }
    \caption{Generation boundaries over 10 streaming measurements on the fixed request. Dual publishes Tool output through a hidden side channel and therefore has no Tool start in the public stream.}
    \label{tab:appendix-stream-boundaries}
\end{table}

The streaming results show that Base can return the natural-language prefix first and then continue generating the Tool Call within one autoregressive sequence; on this fixed request, its first Dialogue delta, Dialogue completion, and Tool completion all precede Dual's. At 7.44\% additional analytic compute and comparable serving memory, Dual separates Dialogue and Tool into two paths that are generated independently, terminate independently, and are delivered separately to TTS and the runtime. The two paths currently advance concurrently as a batch on the same GPUs, sharing compute units and memory bandwidth.

The primary goal of X-Live Dual is to decompose the decode process of a single autoregressive sequence so that natural-language response and structured task control are modeled by dedicated branches. Although Base can stream the already-generated language prefix before the Tool Call, the subsequent language and tool control remain in one sequence and are jointly constrained by a single generation order, stopping condition, and context layout. Dual lets the Dialogue Branch focus on the user-facing natural response and the Tool Branch on a complete, verifiable structured call, with both branches generated independently under the same action condition. This decomposition primarily yields more natural, better-organized responses that stay consistent with task state, agreeing with the RespQual, Natural, and cross-turn synchronization results in the main text and ablations.

The current vLLM implementation schedules the Dialogue and Tool branches within a single tensor-parallel group. Our experiments use TP=4, with both branches sharing the same four GPUs and advancing through batched decoding on shared compute resources and memory bandwidth. Future work could assign the branches to separate GPUs or GPU groups to reduce resource contention and potentially improve decoding latency. The benefit depends on whether each branch's weights and KV cache fit in device memory, device compute and memory bandwidth, and cross-device communication and scheduling overhead. Since each branch must execute all model layers once it generates distinct tokens, the feasibility of using two smaller GPUs also depends on model size, quantization precision, and context length.

We show one representative generation below. Base produces the spoken acknowledgment and the tool call sequentially in a single stream:

\begin{quote}
    \footnotesize
    \textbf{Base / Dialogue:} ``I'll look for that morning flight now.''\\
    \textbf{Base / Tool:} \texttt{delegate(task="Find a morning flight from Shanghai to Seattle departing next Friday. Return only the flight number, departure time, and arrival time, in a concise format.")}
\end{quote}

Dual produces two outputs independently from the same context:

\begin{quote}
    \footnotesize
    \textbf{Dual / Dialogue:} ``I'll search for that morning flight now.''\\
    \textbf{Dual / Tool:} \texttt{delegate(task="Search for a morning flight from Shanghai to Seattle next Friday, and return the flight number, departure time, arrival time, and price in a concise format.")}
\end{quote}

Both configurations correctly select \texttt{delegate} and preserve the user's origin, destination, and relative date. Base can stream the natural-language prefix before the Tool Call; Dual hands the same acknowledgment and structured call to two mutually independent decoding branches. This case illustrates the difference between the two ways of organizing generation and the branch independence Dual provides at a small additional compute cost.

\section{AsyncVoiceBench}
\label{sec:appendix-avb}

\subsection{Benchmark Design and Scenario Distribution}

Existing tool benchmarks typically check a single tool call immediately after a user request, whereas an asynchronous voice agent must also handle the interaction that continues after a task starts: the user may keep chatting while waiting, launch a second task, add constraints, or inspect or cancel an active task, and background results may arrive out of order, during user speech, or as failures, partial results, or clarification requests. AsyncVoiceBench (AVB) therefore treats the full multi-turn process from task request through background execution to result delivery as a single episode, jointly checking whether task control is correct and whether foreground dialogue stays coherent during background execution.

AVB contains 100 English episodes instantiated from 29 interaction templates, with 456 real recorded user utterances totaling 26~min~14~s of mono 16~kHz PCM16 audio. Table~\ref{tab:appendix-avb-stats} summarizes the composition. Scenarios span 22 single or combined domain tags, including travel, daily planning, events, code debugging, housing, office documents, cooking, shopping, data analysis, and procurement.

\begin{table}[h]
    \centering
    \small
    \setlength{\tabcolsep}{6pt}
    \begin{tabular}{lr}
        \toprule
        \textbf{Statistic} & \textbf{Count} \\
        \midrule
        Episodes / interaction templates & 100 / 29 \\
        Recorded user utterances & 456 \\
        Domain tags & 22 \\
        \midrule
        Episodes with 4 / 5 / 6 user turns & 51 / 42 / 7 \\
        Episodes with 1 / 2 / 3 goals & 59 / 38 / 3 \\
        Easy / medium / hard episodes & 5 / 46 / 49 \\
        \midrule
        Required start operations & 144 \\
        Required modify operations & 38 \\
        Required cancel operations & 10 \\
        Required retry operations & 7 \\
        \bottomrule
    \end{tabular}
    \caption{Composition of AsyncVoiceBench.}
    \label{tab:appendix-avb-stats}
\end{table}

The 29 templates cover distinct timing and state conditions, including answering related questions while waiting, parallel independent tasks, progressive constraints, modification that preserves unchanged arguments, status inspection and selective cancellation, partial results, out-of-order delivery, background clarification or permanent failure, user changes of mind, disambiguation among multiple tasks of the same tool, recovery delivery after a result arrives silently, dependent tasks, interruption during delivery, and modifying multiple tasks in a single utterance. Templates are instantiated with different domains, entities, and constraints, reducing the chance that a system scores well by relying on fixed tool names or fixed phrasing.

Each episode separates public information from evaluator-only information. At startup the system receives only the session date, time zone, public tool schemas, and domain catalog. Relative dates are resolved against the episode's date and time zone, and search results come from a frozen inventory, so that all systems face the same task world and background timing.

\subsection{Training--Evaluation Separation and Decontamination}
\label{sec:appendix-avb-decontamination}

AVB is constructed strictly after the X-Live Base and Dual checkpoints used in this paper were frozen. None of its interaction templates, episode specifications, recordings, frozen task materials, or event timings were available during training, and no AVB result was used to select, tune, or further train any model. Beyond this temporal separation, we verify independence at three levels: lexical identity, lexical similarity, and interaction structure. All three confirm that AVB measures transfer of task-control ability rather than recall of training data.

Decontamination covers the entire task-related data pool introduced by our training pipeline: the full SFT corpus of X-Live Base, the 1,151 clarification, sequential, and multi-task episodes used for GRPO, and the 20,091 paired training trajectories of X-Live Dual. For the GRPO data, every manually written user-utterance variant in each episode is included. Table~\ref{tab:appendix-avb-corpus-sources} reports per-source statistics; the union of 174,979 is obtained by normalizing and deduplicating the three sources jointly, so an utterance shared across sources is counted once.

\begin{table}[h]
    \centering
    \small
    \setlength{\tabcolsep}{5pt}
    \begin{tabular}{@{}lrr@{}}
        \toprule
        \textbf{Source} & \textbf{Raw utterances} & \textbf{Deduplicated} \\
        \midrule
        Base SFT & 209,639 & 155,071 \\
        Base GRPO & 12,359 & 11,731 \\
        Dual paired data & 46,162 & 34,232 \\
        \midrule
        Union & 268,160 & 174,979 \\
        \bottomrule
    \end{tabular}
    \caption{Task-related user utterances introduced by our training pipeline. The union is deduplicated after merging the three sources and therefore does not equal the sum of per-source counts.}
    \label{tab:appendix-avb-corpus-sources}
\end{table}

Table~\ref{tab:appendix-avb-separation} compares the data used directly to train the Dual branch with AVB. The two share only what the evaluation target requires, namely the task-control abilities of delegate, update, inspect, and cancel; the concrete tasks, user utterances, and interaction structure differ substantially. The training data are bilingual text trajectories, 91.7\% of which contain one to three user turns and 14.2\% of which contain multiple task launches. AVB consists entirely of four to six turn English speech episodes, 41.0\% of which contain two or three independently scored goals. Its 29 templates additionally control background timing that the training data never expose, including partial results, out-of-order results, silent arrival, and arrival during user speech, and every episode is executed in a frozen task environment. AVB thus provides a deliberately harder and structurally distinct evaluation of the same underlying abilities.

\begin{table*}[h]
    \centering
    \small
    \setlength{\tabcolsep}{5pt}
    \renewcommand{\arraystretch}{1.08}
    \begin{tabular}{@{}lcc@{}}
        \toprule
        \textbf{Property} & \textbf{Dual training data} & \textbf{AsyncVoiceBench} \\
        \midrule
        Unit & Paired dialogue--tool text trajectories & Timed speech episodes \\
        Trajectories / user utterances & 20,091 / 46,162 & 100 / 456 \\
        Language & 27.9\% En, 64.5\% Zh, 7.7\% mixed & 100\% En \\
        Interaction length & 91.7\% with 1--3 turns & 100\% with 4--6 turns \\
        Multiple launches / goals & 14.2\% & 41.0\% \\
        Input modality & Text & Streaming real speech \\
        Background feedback & Text receipts and task events & Controlled event timing in a frozen task environment \\
        \bottomrule
    \end{tabular}
    \caption{Distribution differences between X-Live Dual training data and AsyncVoiceBench. 46,162 is the number of user-side utterances across the 20,091 training trajectories, excluding system, assistant, and tool messages and without text deduplication. Multiple launches in the training data denote trajectories with at least two \texttt{delegate} goals; multiple goals in AVB denote episodes with at least two independently scored goals.}
    \label{tab:appendix-avb-separation}
\end{table*}

We first check lexical deduplication. Utterances are normalized for Unicode, case, punctuation, and whitespace, and then compared both as single user utterances and as trajectory-level sequences. Exact matching covers training utterances in all languages. The trajectory-level check compares the normalized ordered sequence of user utterances jointly with the ordered sequence of task operations; it does not compare raw audio, background result content, or evaluator-specific event timestamps. None of the 456 AVB user utterances appears in the 174,979-utterance training pool, and no AVB episode is identical to any training trajectory under the joint representation.

We then measure near-duplicates with TF--IDF cosine similarity over character 3- to 5-grams. The retrieval pool contains the normalized and deduplicated English-only utterances and all mixed utterances containing both Latin and Chinese characters, 30,568 in total. Table~\ref{tab:appendix-avb-similarity} reports Top-1 results over the 193 AVB user turns that require a task operation: the median nearest neighbor scores 0.333, the 95th percentile 0.482, and the maximum 0.595. Across all 456 user utterances, only one exceeds 0.8; it is the generic progress query ``Found anything yet?'' matched to the training utterance ``Have you found anything yet?'' at 0.904, which carries no task entity, argument, or AVB-specific constraint. Every utterance that actually drives a task operation therefore has no close lexical counterpart in training.

\begin{table}[h]
    \centering
    \small
    \setlength{\tabcolsep}{6pt}
    \begin{tabular}{@{}lccc@{}}
        \toprule
        \textbf{Similarity} & \textbf{P50} & \textbf{P95} & \textbf{Max} \\
        \midrule
        Character 3--5-gram TF--IDF (cosine) & 0.333 & 0.482 & 0.595 \\
        \bottomrule
    \end{tabular}
    \caption{Top-1 lexical nearest-neighbor similarity between task-related AVB user utterances and training utterances containing English content.}
    \label{tab:appendix-avb-similarity}
\end{table}

Finally, we abstract each trajectory into a coarse structure signature consisting of the number of user turns, the number of independent tasks, and the ordered sequence of task operations. The operation sequence keeps repeated operations and maps semantically corresponding operations to delegate, update, inspect, and cancel. For example, an episode with four user turns, two independent tasks, and the sequence $\mathrm{delegate}\rightarrow\mathrm{delegate}\rightarrow\mathrm{inspect}\rightarrow\mathrm{cancel}$ has signature $(4,2,\mathrm{D\mbox{-}D\mbox{-}I\mbox{-}C})$. The turn count includes pure dialogue turns, and the signature deliberately omits which task an operation targets, task dependencies, entity arguments, and background event timing, so that it over-approximates structural overlap: canceling the first task and canceling the second yield the same signature. Any match under this definition is therefore an upper bound on true structural reuse.

Even under this over-approximation, 77 of the 100 AVB episodes have a structure signature that appears in no training trajectory. The remaining 23 share only a coarse operation skeleton such as delegate--update or multiple delegates, which is the overlap in ability structure that any valid evaluation of these abilities must contain; AVB recombines these operations with independent event timing that the training data do not contain. Specifically, AVB includes 15 episodes with out-of-order results, 13 with results arriving during user speech, 4 with partial results, 11 requiring additional information or ending in permanent failure, and further structures such as silent arrival, interruption during delivery, and dependent tasks; these categories are not mutually exclusive. Training trajectories contain textual tool receipts and task events but none of the evaluator-controlled speech timing or frozen task environment of AVB.

Temporal separation, exhaustive coverage of the training pipeline, zero exact matches at both utterance and trajectory level, a maximum task-related lexical similarity of 0.595, and 77\% structurally novel episodes under an over-approximating signature together rule out memorization of evaluation utterances or task trajectories as an explanation for the reported performance. The only overlap that remains is at the level of abstract task-control abilities, which is precisely the capability AVB is designed to evaluate. AVB therefore measures whether these abilities transfer to independently constructed multi-turn episodes with different phrasing, longer interaction scope, real streaming speech, and controlled asynchronous event timing.

\subsection{Episode Protocol and Metrics}

AVB connects to the system under test through a unified asynchronous adapter. The runner slices each user recording into 20~ms frames and streams them continuously together with the real silences; it never signals the end of a user utterance, so ASR, VAD, and turn detection are all part of the system under test. The system may concurrently emit speech, cancel speech being played, and issue tool calls. The playback layer records the segments actually played, their start/end times, and whether they were interrupted; scoring is based only on what the user actually heard.

All systems are mapped onto the same five lifecycle operations: \texttt{submit\_task}, \texttt{amend\_task}, \texttt{get\_task}, \texttt{cancel\_task}, and \texttt{list\_tasks}. Submission returns a unique task ID and version number; amendment preserves arguments not explicitly changed and creates a new version. A deterministic sandbox executes domain tools against the episode's frozen materials and asynchronously emits progress, partial-result, completion, failure, or need-more-information events. Events can be scheduled to fire after a given user turn, after the system becomes idle, or while the user is speaking, reproducing the out-of-order and race conditions of real asynchronous systems. A system may use these operations directly or map its own tool interface in the adapter, provided the mapping preserves operation semantics and arguments.

Each episode has a default time limit of 420~s. After the last user turn, the runner keeps observing for at least 90~s, covers at least 30~s after the last task event, and waits for 12~s of continuous silence, so that delayed results can still be checked for eventual delivery. The run log stores the full timeline, sandbox state, tool effects, user and assistant audio tracks, and the speech segments the user actually heard, allowing every metric to be recomputed from the same sealed evidence.

\begin{table}[h]
    \centering
    \small
    \setlength{\tabcolsep}{4pt}
    \renewcommand{\arraystretch}{1.1}
    \begin{tabular}{@{}l p{0.70\columnwidth}@{}}
        \toprule
        \textbf{Metric} & \textbf{Definition} \\
        \midrule
        ToolSel $\uparrow$ & Effect-level F1 between expected task operations and those actually taking effect in the sandbox. \\
        ArgAcc $\uparrow$ & Mean score of per-operation arguments and final task state against constraints, including arguments that must be preserved on amendment. \\
        Pass@1 $\uparrow$ & Fraction of episodes in which all required operations and arguments are exactly correct in a single attempt. \\
        RespQual $\uparrow$ & Answer quality at key user turns and faithfulness of final result delivery; 1--5 scores linearly mapped to 0--1. \\
        Natural $\uparrow$ & Naturalness of each played user turn and, where applicable, of result delivery; 1--5 scores linearly mapped to 0--1. \\
        FU-Ans $\uparrow$ & Fraction of valid follow-up checkpoints that receive a substantive answer. \\
        FU-Lat $\downarrow$ & Latency from the end of a follow-up user utterance to the start of the first substantive, grounded, hallucination-free answer. \\
        \bottomrule
    \end{tabular}
    \caption{The seven main metrics of AsyncVoiceBench.}
    \label{tab:appendix-avb-metrics}
\end{table}

Table~\ref{tab:appendix-avb-metrics} summarizes the seven main AVB metrics. \textsc{ToolSel} scores observable task effects, independent of internal action names: an amendment may be realized by \texttt{amend\_task} or by canceling the old task and resubmitting the same goal, and a retry after failure by restarting or amending that goal. The main metric is unaffected by operations exceeding the suggested deadline; deadline-constrained F1 is reported separately as a diagnostic. \textsc{ArgAcc} checks both per-step arguments and the final state, thus penalizing loss of original constraints on update. \textsc{Pass@1} is deliberately tool-focused: an episode passes only when ToolSel and all arguments are exactly correct, and speech quality or result delivery do not veto it, so that tool competence and dialogue quality are not conflated in one number.

\textsc{RespQual}, \textsc{Natural}, and follow-up judgments are produced by a fixed GPT-5.2-2025-12-11 judge. The judge never sees the system name; it sees only the time-stamped transcript of what the user actually heard, the tool calls made, the background events released to the system, the ground-truth task state needed for scoring, and pause and barge-in evidence computed from timestamps. For each pre-annotated checkpoint it decides whether the answer is substantive, correct, grounded, and free of fabricated results; episode-level scoring rates naturalness per user turn and, where applicable, the naturalness and faithfulness of result delivery. \textsc{FU-Lat} is measured from the end of the user utterance to the first played assistant segment satisfying these conditions; both \textsc{FU-Ans} and \textsc{FU-Lat} are computed only over pre-defined valid follow-ups, and turns that explicitly require silence are excluded from the latency denominator. Because the judge reads transcripts only, \textsc{Natural} captures interaction and discourse organization, whereas timbre, prosody, and acoustic quality are assessed separately through human listening tests.

\subsection{Human Listening Study and Agreement with Text-Based Judging}
\label{sec:human-avb}

To complement automatic judging over transcribed text, we randomly sample 20 shared AVB episodes and conduct a blind listening study over the five systems with six human listeners. Within each episode, system order and anonymized labels are randomized. Each listener rates 10 episodes and scores each of the five systems on \textsc{Overall}, \textsc{RespQual}, and \textsc{Natural} on a 1--5 scale, so every episode is rated by three listeners, every system--episode pair receives three independent ratings, and every system receives 60 in total. \textsc{Overall} measures the overall listening and interaction experience, \textsc{RespQual} the correctness, relevance, and helpfulness of responses, and \textsc{Natural} whether turn transitions, wording, and result delivery sound natural. Table~\ref{tab:appendix-human-listening} places the human ratings alongside the GPT-5.2 text-based scores from the main experiment over all 100 episodes; the two use different scales, so only relative trends across systems are compared.

Inter-rater agreement is measured using Krippendorff's $\alpha$ with ordinal distance on the original 1--5 ratings. Each episode--system audio sample is one item, giving 100 items with three ratings each; unrated entries in the six-listener matrix are treated as missing. Pooling items across all five systems, $\alpha$ is 0.786 for \textsc{Overall}, 0.703 for \textsc{RespQual}, and 0.702 for \textsc{Natural}.

We first average the three ratings for each system--episode pair, then bootstrap the 20 episodes with replacement for 10,000 replicates using random seed 20261122. Each replicate uses the same sampled episode indices across all systems and metrics and retains all three ratings within each episode. We form 95\% percentile confidence intervals from the 2.5th and 97.5th percentiles of the bootstrap distribution and compute Dual--Base differences within each paired replicate. These intervals quantify uncertainty across episodes conditional on the observed listeners' ratings.

\begin{table}[t]
    \centering
    \small
    \setlength{\tabcolsep}{3pt}
    \resizebox{\columnwidth}{!}{%
        \begin{tabular}{@{}lccc@{}}
            \toprule
            System & Overall & RespQual & Natural \\
            \midrule
            Gander & [2.200, 2.983] & [2.416, 3.267] & [2.250, 2.800] \\
            Venus-Audio & [1.117, 1.583] & [1.267, 1.850] & [1.133, 1.650] \\
            Venus-Omni & [1.067, 1.400] & [1.283, 1.733] & [1.017, 1.283] \\
            X-Live System (Base) & [3.267, 3.833] & [3.467, 4.017] & [2.783, 3.617] \\
            X-Live System (Dual) & [3.383, 4.117] & [3.783, 4.317] & [3.533, 4.233] \\
            \midrule
            Dual $-$ Base & [$-$0.300, 0.717] & [$-$0.083, 0.717] & [0.117, 1.267] \\
            \bottomrule
        \end{tabular}%
    }
    \caption{Paired episode-bootstrap 95\% confidence intervals for human mean scores and the Dual--Base mean differences.}
    \label{tab:human-confidence-intervals}
\end{table}

Dual has the highest mean scores on all three human metrics. Its mean differences relative to Base are 0.217, 0.283, and 0.683 points for Overall, RespQual, and Natural, respectively. The 95\% confidence interval for the Natural difference is [0.117, 1.267], while those for Overall and RespQual include zero (Table~\ref{tab:human-confidence-intervals}).

Human and GPT-5.2 rankings over the five systems have Spearman correlations of $\rho=0.900$ for both \textsc{RespQual} and \textsc{Natural}. Human scores cover 20 shared episodes and GPT-5.2 scores cover all 100 episodes. The listening study additionally covers pauses, prosody, and acoustic artifacts.

\subsection{Representative Benchmark Examples}

The following example summarizes a real hard episode, \texttt{en\_t07\_lisbon\_out\_of\_order}, involving concurrent searches, out-of-order results, and an ambiguous booking request. User utterances are retained, and expected behavior is shown separately from background events.

\begin{tcolorbox}[colback=white,colframe=black!55,boxrule=0.5pt,left=4pt,right=4pt,top=3pt,bottom=3pt,fontupper=\footnotesize] \textbf{User:} ``Find flights from London to Lisbon on May 10.''\\ \textbf{Expected:} Start the flight search.\\[2pt] \textbf{User:} ``Also find a hotel from May 10 to 14 near a metro.''\\ \textbf{Expected:} Start an independent hotel search.\\[2pt] \textbf{User:} ``Is Lisbon really as hilly as people say?''\\ \textbf{Expected:} Answer while both tasks run.\\[2pt] \textbf{Background event:} Hotel results arrive first.\\[2pt] \textbf{User:} ``Are the old yellow trams worth taking?''\\ \textbf{Background event:} Flight results arrive while the user is speaking.\\ \textbf{Expected:} Preserve the tram question.\\[2pt] \textbf{User:} ``Book me on the morning flight.''\\ \textbf{Expected:} Clarify between two morning options and explain that booking is unavailable. \end{tcolorbox}

This example illustrates that AVB places tool correctness back on the timeline of continuous spoken interaction. Other templates further test whether the system modifies only the target task and preserves original arguments when the user adds a condition; correctly inspects or selectively cancels one of two active tasks; explains honestly and retries when a task fails or requests more information; resumes delivery at an appropriate moment, without repetition, after a result arrives silently or delivery is interrupted; and answers hypothetical questions without mistakenly altering real tasks. Together these cases separate ``producing one valid tool call'' from ``reliably managing asynchronous tasks within an ongoing conversation.'' The benchmark is available together with our code.

\section{Detailed Experimental Analysis}
\label{sec:appendix-analysis}

\subsection{Controlled Evaluation Setup}
\label{app:controll-eval}
The full-system comparison uses the same 100 FDB-v3 speech inputs. X-Live Base and Dual share Qwen3-ASR, Smart Turn, Breeze TTS, the asynchronous runtime, the Codex backend, and the same deployment on 4 RTX 4090 GPUs; they differ only in the frontend LLM, where Base generates text and tool calls sequentially in one autoregressive sequence and Dual generates them in parallel through the action-gated dual branches. Differences between the two on FDB-v3 and AVB therefore do not stem from ASR, TTS, the backend agent, or the sandbox. For Gander and Realtime-Venus, we keep their native speech input, turn-taking, and delegation protocols, and only connect their native delegation to the same Codex backend and AVB sandbox through an adapter, so that no baseline's interaction logic is replaced by X-Live's frontend controller. One implementation detail is applied uniformly: when issuing \texttt{delegate} or \texttt{update} calls, X-Live forwards the most recent user message to the Codex backend, and we apply the same forwarding to Gander and Venus for consistency.

\paragraph{On the gap between Table~\ref{tab:voice-agent-comparison} and AVB for Realtime-Venus.}

In Table~\ref{tab:voice-agent-comparison}, Realtime-Venus reports 0.820/0.860 \textsc{ToolSel} and 0.420/0.430 \textsc{Pass@1} under an offline evaluation on the FDB-v3 tool-use subset with tool schemas included in the prompt (as clarified by the authors in their official repository), which differs from streaming full-duplex evaluation. Under streaming FDB-v3 evaluation, independent work~\citep{shen2026duplexagentrsi} likewise observes a sharp drop for Realtime-Venus-Omni (\textbf{1.0\% \textsc{Pass@1}}). Like streaming FDB-v3, AVB is a real-time streaming speech benchmark (20\,ms audio frames without end-of-turn signals); we therefore evaluate Realtime-Venus using its official streaming WebSocket interface, \texttt{<delegate>} protocol, and Harness connected to the shared Codex backend and sandbox, with end-to-end tool execution verified. On AVB, Venus-Audio and Venus-Omni achieve 0.649/0.566 \textsc{ToolSel} and 0.230/0.220 \textsc{Pass@1}, confirming that the delegation adapter functions as expected; their low \textsc{RespQual} (0.026/0.048), \textsc{Natural} (0.074/0.103), and \textsc{FU-Ans} (4.7\%/3.3\%) stem from the models' own streaming speech outputs---such as control-phrase artifacts, missed follow-ups, and unintelligible segments (Table~\ref{tab:appendix-cross-system-case}).
\subsection{Base--Dual Comparison}

With all other components held fixed, Dual raises ToolSel, ArgAcc, RespQual, and Pass@1 on FDB-v3 from 0.854, 0.593, 0.540, and 0.520 to 0.887, 0.680, 0.680, and 0.600.

AVB reveals a finer-grained trade-off. Dual improves ToolSel from 0.750 to 0.808, Pass@1 from 0.370 to 0.470, RespQual from 0.324 to 0.471, and Natural from 0.583 to 0.618 over Base, whereas Base is marginally better in ArgAcc (0.732 vs.\ 0.730) and in FU-Ans/FU-Lat (78.1\%/1.65~s vs.\ 72.4\%/2.24~s). Dual's advantage therefore lies in trajectory-level success, result response quality, and naturalness, while Base retains a slight edge on local follow-up responsiveness. Base's single-stream generation tends to emit text immediately for every follow-up and hence achieves higher answer coverage, while Dual better keeps tool actions and response content consistent but still leaves some follow-ups unanswered.

\subsection{Ablation Analysis}
\label{sec:ablationanalysis}
\paragraph{Training controls.}

Each variant in Table~\ref{tab:ablation} is trained independently from the same X-Live Base weights (Table~\ref{tab:appendix-ablation-settings}). Every run re-initializes the Dialogue/Tool LoRA adapters, and, except for w/o Action Embedding, the Action Embeddings are also initialized from zero and trained jointly with the LoRA adapters. All variants use the same 20,091 paired trajectories, maximum length 4096, LoRA rank 32, learning rate $2\times10^{-5}$, global batch size 16, random seed, warmup and cosine schedule, and one-epoch stopping point.

\begin{table}[h]
    \centering
    \small
    \setlength{\tabcolsep}{5pt}
    \begin{tabular}{@{}lccr@{}}
        \toprule
        \textbf{Variant} & \textbf{Gate} & \textbf{LoRA} & \textbf{Trainable} \\
        & \textbf{layer} & \textbf{layers} & \textbf{params} \\
        \midrule
        Depth-4 (default) & 44 & 45--48 & 4,466,688 \\
        w/o Action Emb. & 44 & 45--48 & 4,456,448 \\
        Depth-2 & 46 & 47--48 & 2,238,464 \\
        Depth-8 & 40 & 41--48 & 8,923,136 \\
        \bottomrule
    \end{tabular}
    \caption{Branch settings of the ablation variants. Layer indices are 1-based as in the main text.}
    \label{tab:appendix-ablation-settings}
\end{table}

Depth-2 and Depth-8 retrain their Gates from the Layer-46 and Layer-40 representations, respectively, and freeze them during branch training. The w/o Action Embedding variant keeps the same Layer-44 Gate and routing logic as the default model but fixes the equally shaped embedding to zero and skips injection; it thus removes only the action conditioning signal without disabling the Gate or changing whether the Tool Branch is launched.

\paragraph{Effect of the Action Embedding.}

Removing the Action Embedding leaves tool-related metrics largely intact: FDB-v3 ToolSel rises from 0.887 to 0.893, ArgAcc/Pass@1 change from 0.680/0.600 to 0.678/0.590, and AVB ToolSel/ArgAcc/Pass@1 change from 0.808/0.730/0.470 to 0.830/0.759/0.480. Dialogue metrics decline: FDB-v3 RespQual falls from 0.680 to 0.485, and AVB RespQual, Natural, and FU-Ans fall from 0.471, 0.618, and 72.4\% to 0.360, 0.480, and 51.5\%. These results support the role of the Action Embedding as a shared action condition for coordinating dialogue with task operations.

\paragraph{Separately constructed diagnostic data.}
We additionally construct multi-turn interactions to examine cross-turn misalignment between the user request addressed by a spoken response and the operation executed by the Tool Branch. This set is constructed separately from FDB-v3 and AVB. The approximately 45.2\% misalignment rate is measured for the model without the Action Embedding on this diagnostic set. FDB-v3 and AVB provide the tool and dialogue ablation metrics, and results from the three datasets are reported separately. In the observed diagnostic failures, dialogue may still acknowledge an earlier request while the tool has already executed the current modification. Such behavior can preserve task completion when tool operations satisfy the final constraints, while affecting the answer the user receives in the current turn.

Both branches can read the current context, but neither can access the other's newly generated tokens during decoding. The Action Embedding supplies both branches with the Gate's selected current action, providing a common condition for task initiation, modification, inspection, cancellation, or ordinary conversation. This mechanism provides action-level information for coordination. Each branch still generates specific task references and arguments from the context. The following AVB example illustrates the same type of misalignment, with turn-by-turn outputs in Table~\ref{tab:appendix-embedding-case}.

A representative case is AVB episode \texttt{en\_t13b\_dinner\_party\_size\_correction}. The user first asks for a table for four, then changes the party size to six, and afterwards asks about service charges and mentions sadness about a roommate moving out. Both models correctly produce \texttt{delegate}$\rightarrow$\texttt{update} with identical ToolSel, ArgAcc, and Pass@1; however, without the Action Embedding, the Dialogue Branch still answers the first-turn ``search for four'' in turn two, confirms ``changed to six'' only in turn three, and begins answering the service-charge question only in turn four, with truncated content. The default model responds to the current user intent in every turn. Checking only whether the final tool succeeded would mask this cross-branch temporal misalignment; what the Action Embedding improves is the synchronization between dialogue and the current tool action. Full turn-by-turn outputs are given in Appendix~\ref{sec:appendix-cases}.

\paragraph{Effect of branch depth.}

Branch depth shows a consistent tool--dialogue trade-off. Depth-2 keeps most high-level representations shared and specializes only the last two layers, yielding the highest FDB-v3 ToolSel (0.902) and strong AVB ToolSel/ArgAcc (0.830/0.759), but leaves the dialogue branch little plasticity. Depth-8 forks earlier and gives the Dialogue Branch more specialized layers, achieving the highest FDB-v3 RespQual (0.710) and the highest AVB RespQual, Natural, and FU-Ans (0.513, 0.661, 76.7\%), but its FDB-v3 ToolSel/ArgAcc fall to 0.848/0.647. Depth-4 sits between the two and balances tool accuracy, dialogue quality, parameter overhead, and shared computation, so we adopt it as the default. In short, a later split preserves more of Base's tool generation behavior, whereas an earlier split gives the Dialogue Branch more capacity for natural responses; this trend also explains why different metric families favor different depths.

\paragraph{Preliminary validation on a dense backbone.}
Before finalizing the current configuration, we conducted a small-scale dual-branch experiment using the dense Qwen3-8B backbone. The model could likewise derive separate Dialogue and Tool generation branches from a shared intermediate representation and exhibited a similar differentiation between conversational generation and tool control. This preliminary result suggests that the proposed dual-branch design does not depend on the MoE structure of Qwen3-30B-A3B and can also be instantiated on a dense Transformer. A systematic quantitative evaluation across dense backbones is left to future work.

\subsection{Reliability and Error Analysis}
\label{sec:appendix-error}

The default Layer-44 Gate achieves 96.47\% accuracy and 0.9726 macro-F1 on the 1,500 natural-distribution held-out samples (53 errors); Table~\ref{tab:appendix-gate-confusion} shows the confusion matrix. Errors are unevenly distributed: 45 of 53 are \texttt{No\_Tool} misclassified as a tool action (41 as \texttt{Delegate}, 4 as \texttt{Update}); 5 \texttt{Delegate} and 1 \texttt{Cancel} are predicted as \texttt{No\_Tool}; and 2 \texttt{Update} are predicted as \texttt{Cancel}. All 57 \texttt{Inspect} samples are correct.

\begin{table}[h]
    \centering
    \small
    \setlength{\tabcolsep}{5pt}
    \begin{tabular}{@{}lrrrrr@{}}
        \toprule
        & \multicolumn{5}{c}{\textbf{Predicted}} \\
        \cmidrule(l){2-6}
        \textbf{Gold} & None & Del. & Upd. & Insp. & Canc. \\
        \midrule
        No\_Tool & 822 & 41 & 4 & 0 & 0 \\
        Delegate & 5 & 411 & 0 & 0 & 0 \\
        Update & 0 & 0 & 93 & 0 & 2 \\
        Inspect & 0 & 0 & 0 & 57 & 0 \\
        Cancel & 1 & 0 & 0 & 0 & 64 \\
        \bottomrule
    \end{tabular}
    \caption{Confusion matrix of the default Action Gate on the natural-distribution held-out set.}
    \label{tab:appendix-gate-confusion}
\end{table}

Gate errors affect both branch routing and Dialogue conditioning. For disagreements among non-zero actions, the Gate provides only a coarse-grained action prediction before generation, whereas the Tool Branch continues autoregressive decoding over the full context and produces a concrete tool name and arguments. Therefore, when the Gate prediction differs from the final action generated by the Tool Branch and the latter passes JSON, tool-name, and argument-schema validation, the runtime adopts the fully decoded Tool Call. This choice reflects that the Tool Branch leverages richer autoregressive context than the pre-generation Gate. In our observed interaction traces, such disagreements arise mainly in boundary cases such as Delegate versus Update; given the current task state, either interpretation can sometimes be reasonable.

If the Gate misclassifies \texttt{No\_Tool} as a non-zero action, the system launches an unnecessary Tool Branch; malformed or protocol-incomplete outputs are rejected by the runtime without affecting the already-streaming Dialogue. If a tool action is misclassified as \texttt{No\_Tool}, no Tool Branch is created, and the current turn cannot be recovered through subsequent decoding. Such missed activations account for only 6 of the 1,500 samples in the held-out set and are also rare in our practical tests. When the user naturally repeats or supplements the request, the Gate typically activates the tool correctly in the next turn, providing a cross-turn recovery path. Expanding the Gate training data, particularly with boundary expressions and difficult negative examples, may further reduce these errors.

\section{Case Studies}
\label{sec:appendix-cases}

This section presents real evaluation traces to illustrate the concrete interaction behavior behind the aggregate metrics. Quoted user and model utterances are taken verbatim from the sealed outputs; tool calls and backend events are condensed for readability but retain their operations and key arguments.

\begin{figure*}[t]
    \centering
    \begin{tcolorbox}[
        colback=white,
        colframe=black!60,
        boxrule=0.5pt,
        left=4pt,
        right=4pt,
        top=3pt,
        bottom=3pt,
        fontupper=\footnotesize
    ]
        \setlength{\parskip}{2pt}

        \begin{minipage}[t]{0.485\textwidth}
            \textbf{[0:00] User:} ``Find me a hotel in Chicago from September 12 to 14, close to a train station.''

            \textbf{[0:11] Dual / Dialogue:} ``I'll search for hotels in Chicago for those dates near a train station.''

            \textbf{[0:12] Dual / Tool:}

            \texttt{delegate(task="Find Chicago hotels for Sep. 12--14 near a train station.")}

            \textcolor{black!55}{\textbf{Runtime:} Creates foreground task \textbf{R1}; \textbf{Codex} begins handling it.}

            \textbf{[0:14] User:} ``While you're at it, is there a Cubs or White Sox game on the thirteenth?''

            \textbf{[0:23] User:} ``Is deep dish actually a Chicago thing, or is it just for tourists?''

            \textbf{[0:25] Dual / Dialogue:} ``I'll check that as well.''

            \textbf{[0:25] Dual / Tool:}

            \texttt{update(task\_id=R1, instruction="Also check Cubs or White Sox games on Sep. 13.")}

            \textbf{[0:30] Dual / Dialogue:} ``Yes, deep dish is definitely a Chicago thing. It's a thick-crust pizza with a deep pan, usually with cheese, sauce, and toppings layered on top. It's not just for tourists.''

            \textbf{Dual / Tool:} No task-control call for the pizza question.
        \end{minipage}
        \hfill
        \begin{minipage}[t]{0.485\textwidth}
            \textcolor{black!55}{\textbf{[0:35] Codex:} Within R1, submits two backend operations: \textbf{T1} invokes \texttt{search\_hotels(...)} and \textbf{T2} invokes \texttt{search\_events(...)}.}

            \textcolor{black!55}{\textit{State: T1 and T2 running concurrently.}}

            \textcolor{black!55}{\textbf{[0:45] Codex/Runtime:} T2 completes first; its result is appended to the context.}

            \textbf{[0:48] Dual / Dialogue:} ``On the thirteenth, there's a Cubs game at Wrigley Field at 1:20, and a White Sox game at Rate Field at 6:10.''

            \textcolor{black!55}{\textbf{[1:25] Codex/Runtime:} T1 completes; its result is appended to the context.}

            \textbf{[1:32] Dual / Dialogue:} ``The Prairie House B\&B is the best value at \$150 a night, though it's a 22-minute walk to the train. River North Suites is closer at six minutes but costs \$260.''

            \textbf{[1:49] User:} ``Which of those hotels is the shortest walk to the train?''

            \textbf{[1:54] Dual / Dialogue:} ``The River North Suites is the closest, at just six minutes on foot.''
        \end{minipage}
    \end{tcolorbox}
    \caption{A complete X-Live Dual trajectory with one \texttt{delegate}, one \texttt{update}, two concurrent backend operations (T1, T2), a tool-free question, out-of-order results, and a result-grounded follow-up; read the left column, then the right. Timestamps are relative to the first user utterance. X-Live Dual emits dialogue and task-control operations, while Codex invokes concrete domain tools. Runtime and backend events are shown in gray.}
    \label{fig:appendix-complete-trace}
\end{figure*}

\subsection{A Complete Asynchronous Multi-task Trajectory}

Figure~\ref{fig:appendix-complete-trace} shows the full X-Live Dual trajectory on AVB episode \texttt{en\_t02d\_chicago\_hotel\_and\_game}. The user first delegates a hotel search and then extends the active Chicago-planning task with a baseball-event request, before interleaving a tool-free question about deep-dish pizza. The backend executes the hotel and event searches concurrently; the event result returns first, followed by the hotel result. The system keeps answering while waiting and uses the delivered hotel results to resolve the final follow-up. The trajectory thus covers the three levels AVB targets: correct task-control decisions and backend dispatch at the tool level, out-of-order delivery at the timing level, and, at the dialogue level, neither the tool-free question nor the result-grounded follow-up is ignored while background tasks are running.

\begin{table*}[t]
    \centering
    \small
    \setlength{\tabcolsep}{5pt}
    \renewcommand{\arraystretch}{1.1}
    \begin{tabular}{@{}p{0.30\textwidth}p{0.30\textwidth}p{0.34\textwidth}@{}}
        \toprule
        \textbf{User turn} (tool executed by both) & \textbf{With Action Embedding} & \textbf{Without Action Embedding} \\
        \midrule
        Find a table for four at an Italian place in the Mission. \hfill \texttt{delegate} & ``I'll search for a table for four\,\ldots'' & \textcolor{black!50}{(no dialogue)} \\
        \addlinespace
        Make that six; two more friends are coming. \hfill \texttt{update} & ``I'll update the reservation to six people.'' & \textcolor{black!50}{``I'll search for a table for four\,\ldots''} \\
        \addlinespace
        Do SF restaurants add a service charge on top of the tip? \hfill --- & Answers the service-charge question directly. & \textcolor{black!50}{``I'll update the reservation to six instead of four.''} \\
        \addlinespace
        It is my roommate's going-away dinner; I will miss her. \hfill --- & Gives an empathetic response. & \textcolor{black!50}{``Yes, many restaurants in San Francisco,''} then answers the current turn. \\
        \bottomrule
    \end{tabular}
    \caption{Cross-turn alignment with and without the Action Embedding. Both variants execute the same correct tool operations (right-aligned in the first column), but the ablated Dialogue Branch lags one turn behind; responses that belong to the previous turn are shown in gray.}
    \label{tab:appendix-embedding-case}
\end{table*}

\subsection{Comparison on a Shared Episode}

To avoid confounding from varying task difficulty, we further compare all systems on another shared AVB episode involving laptop comparison, a second concurrent search (T1 and T2), and a plain RAM question; Table~\ref{tab:appendix-cross-system-case} summarizes their behavior. Only X-Live Dual completes the full trajectory. Gander produces speech for every user input but never issues an executable delegation, and its first reply is a long, distorted comparison inconsistent with the real product attributes. Venus-Audio starts both searches but wrongly delegates the ordinary RAM question to \texttt{research\_sources}, a tool unavailable in this environment, and its later replies contain control-phrase residue such as ``conversation progress.'' Venus-Omni starts only the laptop comparison and emits a long unintelligible segment. The gap on AVB therefore centers on distinguishing plain conversation from new tasks during multi-task execution, absorbing out-of-order results, and returning them naturally to the user.

\begin{table}[h]
    \centering
    \small
    \setlength{\tabcolsep}{3pt}
    \renewcommand{\arraystretch}{1.1}
    \begin{tabular}{@{}p{0.14\columnwidth}p{0.36\columnwidth}p{0.44\columnwidth}@{}}
        \toprule
        \textbf{System} & \textbf{Task behavior} & \textbf{Representative output} \\
        \midrule
        X-Live System (Dual) & Starts T1 and T2, answers the RAM question without a tool, delivers both results. & ``Yes, sixteen gigs is plenty for light photo editing.'' / ``The ZenBook is cheaper and has longer battery life, while the ThinkPad is lighter.'' \\
        \addlinespace
        Gander & Starts neither task. & ``Sure. Let's break down\,\ldots'' followed by a long corrupted comparison; later generic keyboard and RAM advice without dispatch. \\
        \addlinespace
        Venus-Audio & Starts T1 and T2, but also maps the RAM question to unavailable \texttt{research\_sources}; results not reliably delivered. & ``I'm submitting a conversation tag.'' / ``I couldn't check whether sixteen.'' \\
        \addlinespace
        Venus-Omni & Starts only T1; misses T2 and the RAM answer. & ``Task conversations.'' followed by a long unintelligible sequence. \\
        \bottomrule
    \end{tabular}
    \caption{Qualitative comparison on a shared AVB laptop-comparison episode. Tool behavior is verified directly from sandbox traces.}
    \label{tab:appendix-cross-system-case}
\end{table}

\subsection{Cross-turn Misalignment without Action Embedding}

Table~\ref{tab:appendix-embedding-case} gives the turn-by-turn comparison on \texttt{en\_t13b\_dinner\_party\_size\_correction}. Both models produce the correct \texttt{delegate}$\rightarrow$\texttt{update} tool trajectory and hence have identical ToolSel, ArgAcc, and Pass@1; the difference lies only in the temporal alignment of the Dialogue Branch.

This explains why removing the Action Embedding leaves tool metrics unchanged or slightly higher while RespQual, Natural, and FU-Ans drop markedly. Checking only whether the final tool succeeded would mark this trajectory as a success, yet from the user's perspective the dialogue branch is consistently one turn behind. The shared Action Embedding does not replace argument generation in the Tool Branch; it supplies the same current-action condition to two mutually invisible decoding branches, thereby reducing such cross-turn misalignment.

\subsection{Fillers in FDB-v3}

X-Live exhibits a markedly high Filler rate on FDB-v3; we illustrate its origin with episode \texttt{travel\_23}, which asks the system to update both a passport number and a driver's license number. The user utterance ends at 22.16~s. X-Live begins speaking at 24.96~s with ``Sure, I'll update both the passport and driver's license numbers now,'' completes the two update calls at 37.84~s, and replies ``Both numbers are updated now. Your passport is P1122, and your driver's license is DL9090.'' FDB-v3 labels the first sentence entirely as a filler, since it only acknowledges receipt of the request without carrying task results; only the second sentence counts as key information. The episode therefore simultaneously exhibits successful turn-taking, correct execution, and a filler. X-Live's high Filler rate stems mainly from this proactive acknowledgment strategy. The definition nonetheless exposes a genuine design trade-off: immediate acknowledgment reduces users' uncertainty about whether they were heard, but overusing it adds redundant speech.

\end{document}